\documentclass[10pt,superscriptaddress,twocolumn,english,showpacs,amsmath,amssymb,aps,prb,reprint,floatfix,longbibliography]{revtex4-2}
\usepackage{graphicx}
\usepackage{booktabs}
\usepackage{amsmath}
\usepackage{physics}
\usepackage{amssymb}
\usepackage{mathrsfs}
\usepackage{colordvi}
\usepackage{verbatim}
\usepackage{xcolor}
\usepackage{multirow}
\usepackage{mathrsfs}
\usepackage{epsfig}
\usepackage{lipsum}
\usepackage{enumitem}
\usepackage{amsfonts}

\newcommand{\be}{\begin{equation}}
\newcommand{\ee}{\end{equation}}
\newcommand{\bea}{\begin{eqnarray}}
\newcommand{\eea}{\end{eqnarray}}
\usepackage[unicode=true, breaklinks=false, pdfborder={0 0 1}, backref=false,
colorlinks=true, linkcolor=blue, urlcolor=blue, citecolor=blue]{hyperref}%
\providecommand{\U}[1]{\protect\rule{.1in}{.1in}}

\setcitestyle{numbers,square}
\begin{document}
\title{Robust superconducting and excitonic states at Twofold Higher-Order Van Hove Singularities in Hexagonal Lattices}
\author{Xinloong Han}\email{hanxinloong@gmail.com}
\affiliation{Department of Physics, Capital Normal University, Beijing 100048, China}
 \author{Xianxin Wu}\email{xxwu@itp.ac.cn}
 \affiliation{Institute of Theoretical Physics,
Chinese Academy of Sciences, Beijing 100190, China}

\date{\today}
\begin{abstract}


We investigate competing electronic instabilities in hexagonal systems hosting twofold higher-order van Hove singularities at two valleys using the parquet renormalization group approach. Owing to the power-law divergence of the density of states in two dimensions, particle-particle and particle-hole susceptibilities exhibit identical low-energy scaling, placing superconducting and particle-hole instabilities on equal footing. This unique feature gives rise to strong competition among unconventional intervalley superconductivity, intervalley-coherent order, and excitonic order. We further demonstrate that band-umklapp scattering plays a crucial role in selecting the leading instability by simultaneously enhancing intervalley pairing and reshaping the particle-hole channel. Depending on the strength and sign of the band-umklapp interaction, the system exhibits robust superconducting and excitons, controlled by the corresponding stable fixed trajectory. Our results establish twofold higher-order van Hove singularities as a promising platform for realizing and tuning exotic correlated orders driven by the interplay between Cooper and excitonic fluctuations.

\end{abstract}
 \maketitle

\section{Introduction}
The study of van Hove singularities (VHSs) has long provided an important route toward understanding correlation-driven instabilities in condensed matter systems, owing to the enhanced density of states near the Fermi level\cite{vanHove1953,schulz1987superconductivity,Dzyaloshinsk1987,Furukawa,markiewicz1997survey,le2009superconductivity,le2009superconductivity,nandkishore2012chiral}. In two-dimensional materials, VHSs can strongly amplify interaction effects and promote a variety of symmetry-breaking ordered phases, including superconductivity, density waves, and excitonic orders. Recent developments in moiré materials\cite{Santos2007graphene,Classen2019triangular,isobe2018unconventional,li2010observation,Lin2019chiral}, honeycomb-lattice systems~\cite{nandkishore2012chiral}, transition metal dichalcogenides (TMDs)\cite{Kim2018importance,Slagle2020charge,Hsu2021spinvalley,wan2023superconducting,knuppel2025correlated}, and kagome metals\cite{Ronny2012,qianghuawang2013,kiesel2013unconventional,Wuprx2021,hu2022rich,kang2022twofold} have renewed interest in the role of VHSs in generating exotic many-body phenomena.

Particularly intriguing are kagome metals hosting multifold VHSs at M points\cite{Wuprx2021,hu2022rich,kang2022twofold,scammell2023chiral}, where two of the saddle points exhibit opposite energy dispersions, while another displays a flat dispersion along the M-K line and is of a higher-order nature. In contrast to conventional VHSs with logarithmic divergences, such higher-order VHSs give rise to a power-law divergent density of states, leading to significantly enhanced correlation effects at low energies\cite{Shtyk2017electr,yuan2019magic,Isobe2019supermetal,classen2020,Efremov2019PRL,han2023enhanced,han2024robust,jdr9-4f95}. The presence of multiple valleys further enriches the interplay between intra-valley and inter-valley scattering channels, making these systems a natural platform for investigating competing electronic instabilities\cite{schaibley2016valleytronics,vitale2018valleytronics}. These band structures are relevant to a variety of hexagonal materials, including transition metal dichalcogenides and engineered two-dimensional systems, where valley degrees of freedom coexist with strong electronic interactions.


Two fold higher-order VHSs can emerge with extenral tunning in moiré systems\cite{bi2021excitonic, wu2023pair}. An important consequence of the twofold VHSs at $K$/$K^\prime$ valleys in triangular or hexagonal lattices is that both particle-particle and particle-hole susceptibilities become strongly enhanced and remain equally relevant in the low-energy limit without tuning nesting parameters, in contrast to conventional VHSs. The simultaneous enhancement of particle-hole and particle-particle fluctuations naturally gives rise to a rich variety of interaction-driven electronic orders. In the particle-hole channel, the enhanced susceptibilities can stabilize excitonic condensates\cite{keldysh2024possible,Kohn1967exictonicIn,halperin1968excitonic,littlewood1996possibilities,portengen1996theory,cercellier2007evidence,zhu2015exciton,liu2017quantum,kogar2017signatures,wang2019evidence,ma2021strongly,jia2022evidence,sun2022evidence,huang2022excitons,chatterjee2022inter,you2022kohn,liu2024visualizing,das2025momentum,Fan2025visuli,Bultinck2020ground,kim2023imaging}, including inter-valley coherent (IVC) states arising from spontaneous electron-hole coherence between the symmetry-related $K$ and $K'$ valleys. Such valley-coherent particle-hole condensates have attracted considerable attention in hexagonal materials, including graphene-based systems\cite{chatterjee2022inter,you2022kohn,liu2024visualizing,das2025momentum,Fan2025visuli} and TMDs\cite{Bultinck2020ground,kim2023imaging}, where the valley degree of freedom plays a central role in correlated electronic phenomena. On the other hand, the equally singular particle-particle fluctuations favor unconventional superconductivity. Since inter-valley scattering processes become increasingly important at low energies, band-umklapp interactions intrinsic to the triangular/hexagonal lattice can qualitatively reshape the competition between particle-hole and particle-particle channels, ultimately determining whether the ground state is dominated by excitonic order, inter-valley coherence, or superconductivity.


In this work, we systematically investigate the competing instabilities induced by twofold higher-order VHSs at K/K' valleys in triangular or hexagonal lattice systems using the parquet renormalization group approach. By treating particle-particle and particle-hole channels on equal footing, we analyze the leading competing instabilities, such as superconductivity, pair density wave, IVC and excitonic orders in the weak-coupling regime. Our results demonstrate that excitonic and IVC orders are robust instabilities driven by enhanced particle-hole fluctuations near  twofold higher-order VHSs. Furthermore, we show that band-umklapp scattering processes are essential for the emergence of superconductivity. These findings highlight the important role of twofold higher-order VHSs and band-umklapp scattering in shaping the phase competition of hexagonal valley systems, including TMD-based materials and related two-dimensional platforms.

\begin{figure*}[ht]
\includegraphics[width=0.8\textwidth]{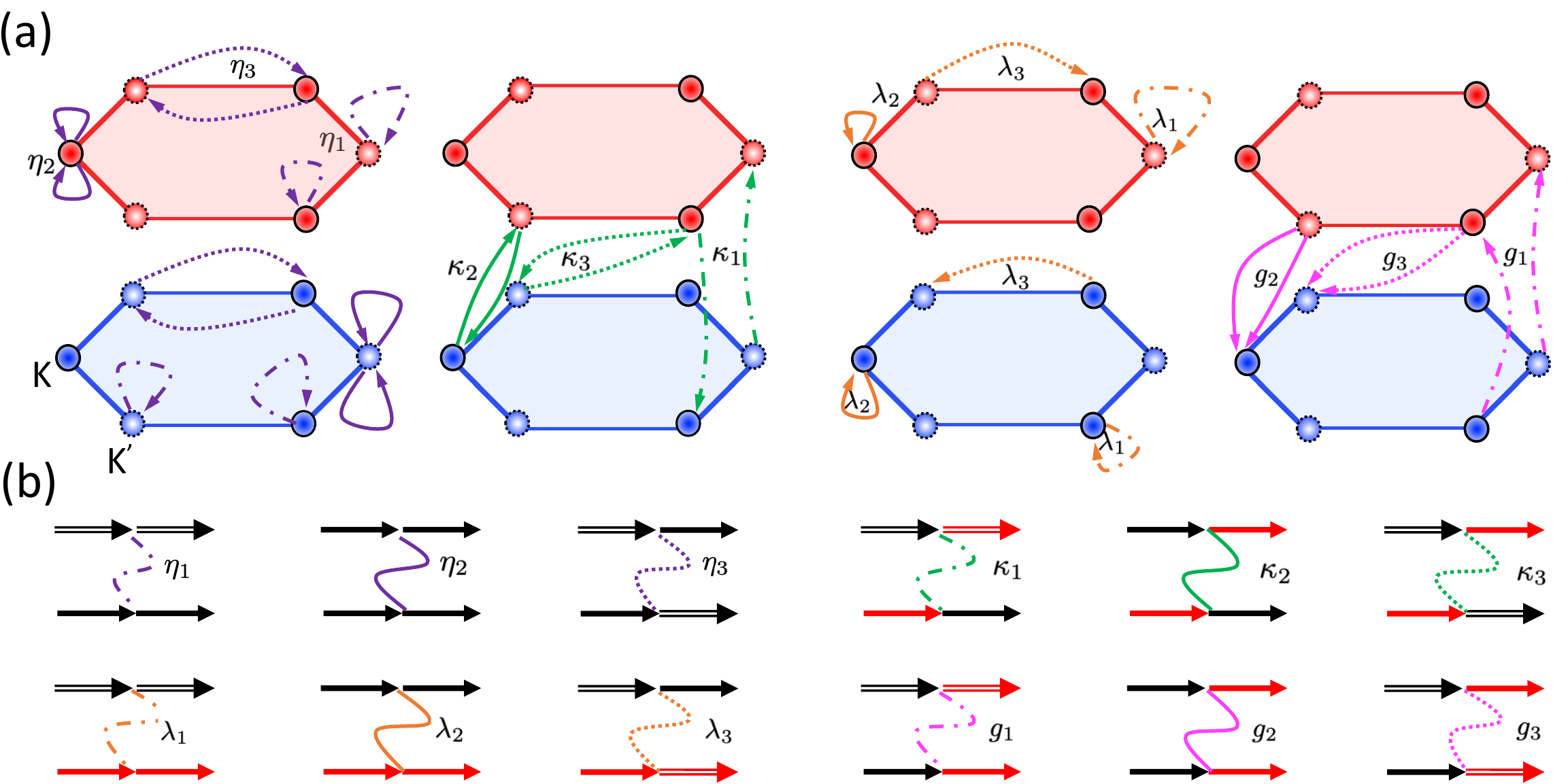}
\caption{Scattering processes allowed by momentum and energy conservation. (a) Vivid diagrammatic presentation of possible interactions, involving bands and valleys. Here the red (blue) patches located at $K$ and $K^{\prime}$ denotes their origins from the "+
" ("-") band. The circles with black solid/dashed edge means the $K$/$K^{\prime}$ valley in the first Brillouin zone. The purple, green, brown and pink lines are the intra-band, band-backward, inter-band forward and band-umklapp scattering processes, respectively. (b) The Feynman diagrams describe these scattering processes. The arrows with double or solid lines represent the electrons or holes at different valleys. The black and red colors denote different bands. }
\label{fig:Fig1}
\end{figure*}


\section{The low-energy Model}\label{Model}


We consider a tight-binding model on a triangular lattice subjected to a nontrivial flux pattern~\cite{wu2023pair}. By tuning the hopping amplitudes and the magnetic flux, the band structure can be engineered to host twofold higher-order VHSs at the $K$ and $K'$ valleys. Such a lattice mode and the resulting VHSs can be experimentally realized in twisted transition metal dichalcogenide and twisted graphene systems~\cite{zang2021hartree,zhang2019bridging,wu2023pair}.
The low-energy effective model is obtained by expanding the dispersion around the $K$/$K'$ point up to the third order in momentum $\bm{k}$ and the lowest-order term allowed by the $C_3$ rotational symmetry takes the form $k_x^3-3 k_x k_y^2$.
Therefore, the  effective low-energy in the vicinity of inequivalent saddle points can be written as,
\bea
H_0=&&\sum_{\tau\alpha\sigma}\hat{c}_{\tau\alpha\sigma}^{\dagger}(\epsilon_{\tau\alpha,{\bf k}}-\mu)\hat{c}_{\tau\alpha\sigma},
\eea
where $\tau$ is the valley index, denoting the electrons at the ${K}/{K^{\prime}}$ point. We use the symbol $\alpha=\pm$ to label the upper and lower band. The electrons carry spin $\sigma=\uparrow,\downarrow$. The bare dispersion for the $\alpha$ band at $K$ point is $\epsilon_{{K}\alpha,{\bf k}}= \alpha(k_x^3-3 k_x k_y^2+m)$ with $m\geq 0$. The dispersions at ${K}^{\prime}$ can be obtained by taking the time-reversal transformation $\mathcal{T}: c_{K\alpha,\bf k} \rightarrow c_{K^{\prime}\alpha,-\bf k}$. The chemical potential is denoted as $\mu$. 
Since the long-range Coulomb interaction is screened due to the high density of states, we can only consider the electrons near the saddle points without loss of key quantities of the system.
The interaction Hamiltonian $H_{int}$ contains inter-band forward interaction term $H_{\lambda}$, inter-band backward interaction $H_{\kappa}$ and intra-band interaction $H_{\eta}$ allowed by the momentum and energy conservation.  The inter-band umklapp interaction term $H_{g}$ will satisfy the energy conservation when the energy gap $2m$ between the conduction and valence band vanishes. Thus one can write the interaction as $H_{int}=H_{\lambda}+H_{\kappa}+H_{\eta}+H_{g}$\cite{scammell2023chiral} as shown in Fig. \ref{fig:Fig1}. They are given as follows
\begin{figure*}[ht]
\includegraphics[width=0.8\textwidth]{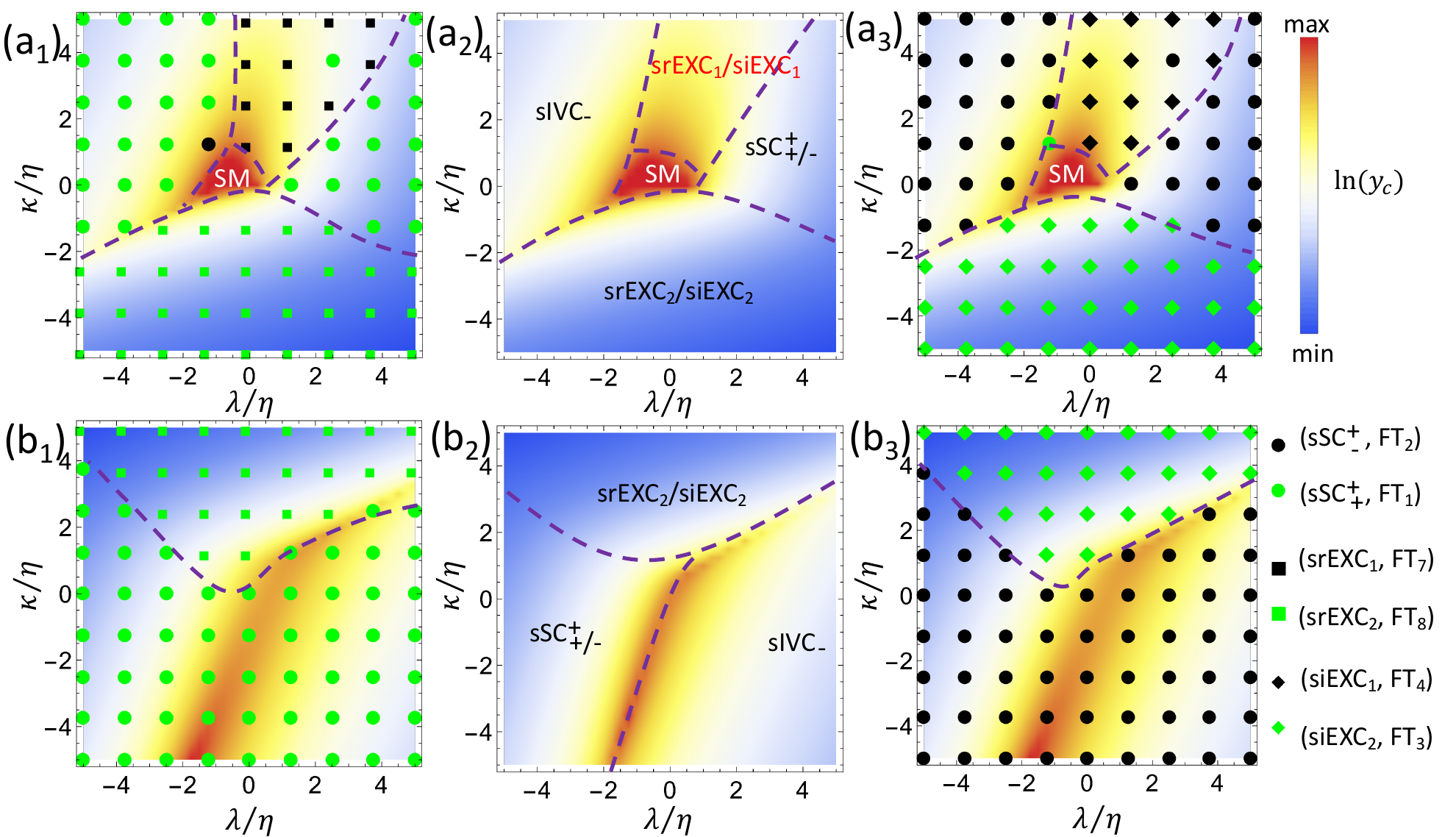}
\caption{Phase diagrams in the parameter space $(\lambda/\eta,\kappa/\eta)$. The upper panels (a$_1$–a$_3$) are obtained for a repulsive intra-band scattering strength $\eta=0.01$, while the lower panels (b$_1$–b$_3$) correspond to an attractive case with $\eta=-0.01$. The inter-band umklapp scattering strength is fixed to $g=-0.01$ in panels (a$_1$) and (b$_1$), $g=0$ in panels (a$_2$) and (b$_2$), and $g=0.01$ in panels (a$_3$) and (b$_3$). The purple dashed lines denote the phase boundaries separating different ordered states. We use different marks with colors to indicate different phases controlled by the corresponding fixed trajectories FT$_i$ (see table \ref{tab:FTs}). sSC$^{+}_{+}$ and sSC$^{+}_{-}$ denotes spin-singlet intra-band superconducting state, with the same and opposite sign in the band space, respectively (see Eq. (\ref{eq:SC})). srEXC$_{1/2}$ and siEXC$_{1/2}$ denote the spin-singlet excitons (see Eq. (\ref{eq:exciton})). SM denotes the supermetal phase, in which no instability occurs\cite{Isobe2019supermetal}. The colorbar represents $\ln (y_c)$, where $\ln (y_c)$ is the critical RG time at which coupling constant diverges.} 
\label{fig:Fig2}
\end{figure*}

\begin{widetext}
\bea
&&H_{\lambda}=\frac{1}{2}\sum_{\tau\alpha;\sigma\sigma^{\prime}}\left(\lambda_1\hat{c}_{\tau\alpha\sigma}^{\dagger}\hat{c}^{\dagger}_{\bar{\tau}\bar{\alpha}\sigma^{\prime}}\hat{c}_{\bar{\tau}\bar{\alpha}\sigma^{\prime}}\hat{c}_{\tau\alpha\sigma}+\lambda_2\hat{c}_{\tau\alpha\sigma}^{\dagger}\hat{c}^{\dagger}_{\tau\bar{\alpha}\sigma^{\prime}}\hat{c}_{\tau\bar{\alpha}\sigma^{\prime}}\hat{c}_{\tau\alpha\sigma}+\lambda_3\hat{c}_{\tau\alpha\sigma}^{\dagger}\hat{c}^{\dagger}_{\bar{\tau}\bar{\alpha}\sigma^{\prime}}\hat{c}_{\tau\bar{\alpha}\sigma^{\prime}}\hat{c}_{\bar{\tau}\alpha\sigma}\right), \\
&&H_{\kappa}=\frac{1}{2}\sum_{\tau\alpha;\sigma\sigma^{\prime}}\big(\kappa_1\hat{c}_{\tau\alpha\sigma}^{\dagger}\hat{c}^{\dagger}_{\bar{\tau}\bar{\alpha}\sigma^{\prime}}\hat{c}_{\bar{\tau}\alpha\sigma^{\prime}}\hat{c}_{\tau\bar{\alpha}\sigma}+\kappa_2\hat{c}_{\tau\alpha\sigma}^{\dagger}\hat{c}^{\dagger}_{\tau\bar{\alpha}\sigma^{\prime}}\hat{c}_{\tau\alpha\sigma^{\prime}}\hat{c}_{\tau\bar{\alpha}\sigma}+\kappa_3\hat{c}_{\tau\alpha\sigma}^{\dagger}\hat{c}^{\dagger}_{\bar{\tau}\bar{\alpha}\sigma^{\prime}}\hat{c}_{\tau\alpha\sigma^{\prime}}\hat{c}_{\bar{\tau}\bar{\alpha}\sigma}\big),\\
&&H_{\eta}=\frac{1}{2}\sum_{\tau\alpha;\sigma\sigma^{\prime}}\big(\eta_1\hat{c}_{\tau\alpha\sigma}^{\dagger}\hat{c}^{\dagger}_{\bar{\tau}\alpha\sigma^{\prime}}\hat{c}_{\bar{\tau}\alpha\sigma^{\prime}}\hat{c}_{\tau\alpha\sigma}+\eta_3\hat{c}_{\tau\alpha\sigma}^{\dagger}\hat{c}^{\dagger}_{\bar{\tau}\alpha\sigma^{\prime}}\hat{c}_{\tau\alpha\sigma^{\prime}}\hat{c}_{\bar{\tau}\alpha\sigma}\big)+\frac{1}{2}\sum_{\tau\alpha;\sigma}\eta_2\hat{c}_{\tau\alpha\sigma}^{\dagger}\hat{c}^{\dagger}_{\tau\alpha\bar{\sigma}}\hat{c}_{\tau\alpha\bar{\sigma}}\hat{c}_{\tau\alpha\sigma}, \\
&&H_{g}=\frac{\delta_{m,0}}{2}\sum_{\tau\alpha;\sigma\sigma^{\prime}}\big(g_1\hat{c}_{\tau\alpha\sigma}^{\dagger}\hat{c}^{\dagger}_{\bar{\tau}\alpha\sigma^{\prime}}\hat{c}_{\bar{\tau}\bar{\alpha}\sigma^{\prime}}\hat{c}_{\tau\bar{\alpha}\sigma}+g_2\hat{c}_{\tau\alpha\sigma}^{\dagger}\hat{c}^{\dagger}_{\tau\bar{\alpha}\sigma^{\prime}}\hat{c}_{\tau\bar{\alpha}\sigma^{\prime}}\hat{c}_{\tau\alpha\sigma}+g_3\hat{c}_{\tau\alpha\sigma}^{\dagger}\hat{c}^{\dagger}_{\bar{\tau}\alpha\sigma^{\prime}}\hat{c}_{\tau\bar{\alpha}\sigma^{\prime}}\hat{c}_{\bar{\tau}\bar{\alpha}\sigma}\big).
\eea
\end{widetext}
where $\bar{\tau}$ and $\bar{\sigma}$ is the counterpart of $\tau$ and $\sigma$, respectively. Here we ignore the momentum index for these fermionic fields for simplicity. As one can see, the band-umklapp scattering term $H_g$is nonzero when the conduction band and valence band degenerate at ${K}$ and ${K}^{\prime}$ point, and vanishes for the gapped case. We note that the umklapp scattering interactions in the valley space are neglected because they violate the momentum conservation. The twelve distinct interactions are shown in Fig. \ref{fig:Fig1}.  In the rest of this paper, we consider the exact saddle point case $\mu=0$ at the band degeneracy condition $m=0$.

\begin{figure*}[ht]
\includegraphics[width=0.99\textwidth]{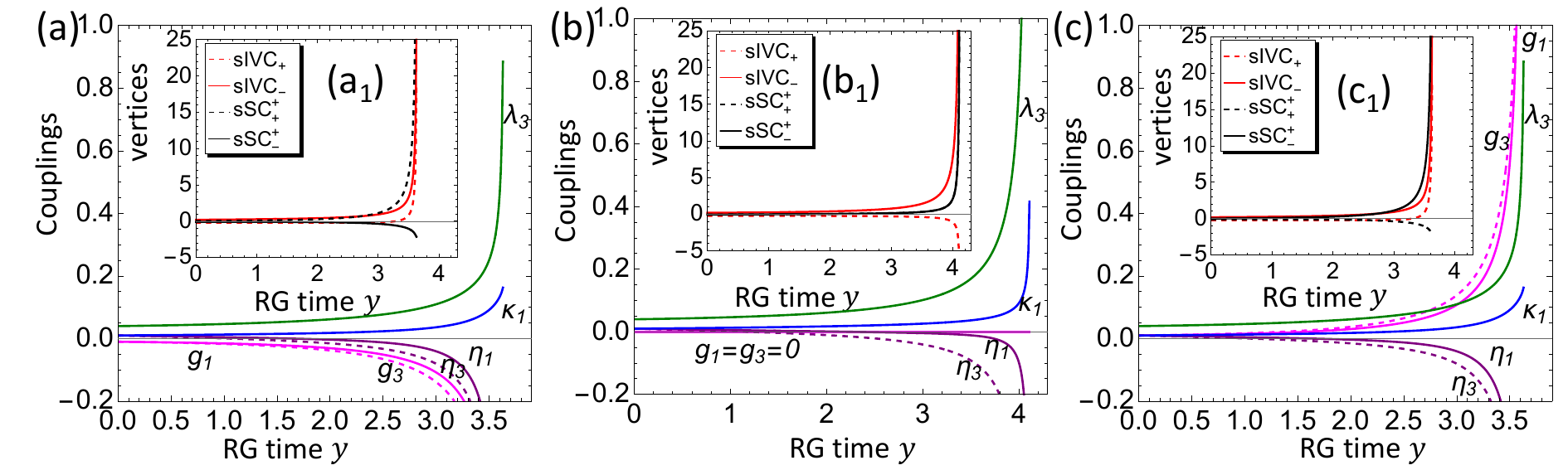}
\caption{RG flows of the coupling constants and corresponding vertices as functions of the RG time $y$ for $\lambda/\eta=4$, $\kappa/\eta=1$, and a fixed initial coupling $\eta=0.01$, with different initial band-umklapp interactions (a) $g=-0.01$, (b) $g=0$, and (c) $g=0.01$. The flows of $\eta_1$, $\eta_3$, $\kappa_1$, $\lambda_3$, $g_1$, and $g_3$ are represented by the purple solid, purple dashed, blue solid, green solid, pink solid, and pink dashed curves, respectively. The insets display the RG flows of the vertices for the corresponding ordered states. The leading instability is identified by the vertices exhibiting the strongest positive divergence as the RG flow approaches the critical scale.}
\label{fig:Fig3}
\end{figure*}

\section{The relevant susceptibilities and RG equations}

To evaluate which kinds of competing instabilities could be relevant in the single-particle level, it is useful to define the susceptibilities in the particle-particle and particle-hole channels, with zero momentum or a finite momentum ${\bf Q}$ transfer, connecting to two different valleys. The particle-hole susceptibilities are defined as
\bea
&&\Pi_{ph}^{\alpha\beta}({\bf 0})=-\frac{T}{V}\sum_{i\omega_m,{\bf k}}G^{{ 0}}_{\tau\alpha}(i\omega_m,{\bf k}) G^{0}_{\tau\beta}(i\omega_m,{\bf k}), \\
&&\Pi_{ph}^{\alpha\beta}({\bf Q}_{\tau})=-\frac{T}{V}\sum_{i\omega_m,{\bf k}}G^{0}_{\tau\alpha}(i\omega_m,{\bf k}) G^{0}_{\bar{\tau}\beta}(i\omega_m,{\bf k}),
\eea
and the particle-particle susceptibilities are given by
\bea
&&\Pi_{pp}^{\alpha\beta}({\bf 0})=\frac{T}{V}\sum_{i\omega_m,{\bf k}}G^{0}_{\tau\alpha}(-i\omega_m,-{\bf k}) G^{0}_{\bar{\tau}\beta}(i\omega_m,{\bf k}),\\
&&\Pi_{pp}^{\alpha\beta}({\bf Q}_{\tau})=\frac{T}{V}\sum_{i\omega_m,{\bf k}}G^{0}_{\tau\alpha}(-i\omega_m,-{\bf k}) G^{0}_{\tau\beta}(i\omega_m,{\bf k}),
\eea
where $G_{\tau\alpha}^{0}(i\omega_m,{\bf k})=1/(-i\omega_m+\varepsilon_{\tau\alpha,{\bf k}})$ with energy $\varepsilon_{\tau\alpha}=\epsilon_{\tau\alpha}-\mu$ is the bare Green's function of fermions at the valley $\tau$ the band $\alpha$. The finite momentum ${\bf Q}_{\tau}$ equals twice the momentum of the valley $\tau$ for our case. Matsubara-frequency for the fermions is taken as $i\omega_m=i(2m+1)T$ with $m=0,\pm 1,\pm 2,\dots,$ and $T$ is the temperature of the system. The volume of the system is given by $V$.


As is well known for conventional VHSs, both the particle-hole susceptibility $\Pi_{ph}^{\alpha\alpha}({\bf Q})$ and the particle-particle susceptibility $\Pi_{pp}^{\alpha\alpha}({\bf 0})$ exhibit double-logarithmic divergences as $\ln^2(\Lambda/T)$ at van Hove filling, where $\Lambda$ denotes the ultraviolet cutoff. The appearance of the double logarithm originates from the interplay of two independent infrared enhancement mechanisms\cite{nandkishore2012chiral}. The first logarithmic factor originates from the logarithmically divergent DOS near a conventional VHS, which enhances all low-energy scattering processes. The second logarithmic contribution depends on the scattering channel. In the particle-hole channel $\Pi_{ph}^{\alpha\alpha}({\bf Q})$, it arises from the approximate nesting between different segments of the Fermi surface connected by the ordering vector ${\bf Q}$. In the particle-particle channel $\Pi_{pp}^{\alpha\alpha}({\bf 0})$, the additional logarithm is generated by the Cooper instability associated with pairing between time-reversed fermions. As a consequence, several symmetry-breaking tendencies, including charge-density-wave (CDW), spin-density-wave (SDW), and superconducting orders, are simultaneously amplified near conventional VHSs\cite{schulz1987superconductivity,Dzyaloshinsk1987,Furukawa,markiewicz1997survey,le2009superconductivity,le2009superconductivity,nandkishore2012chiral}. Their competition is typically governed by the relative strength of nesting and Cooper-channel interactions.

\begin{figure*}[ht]
\includegraphics[width=0.99\textwidth]{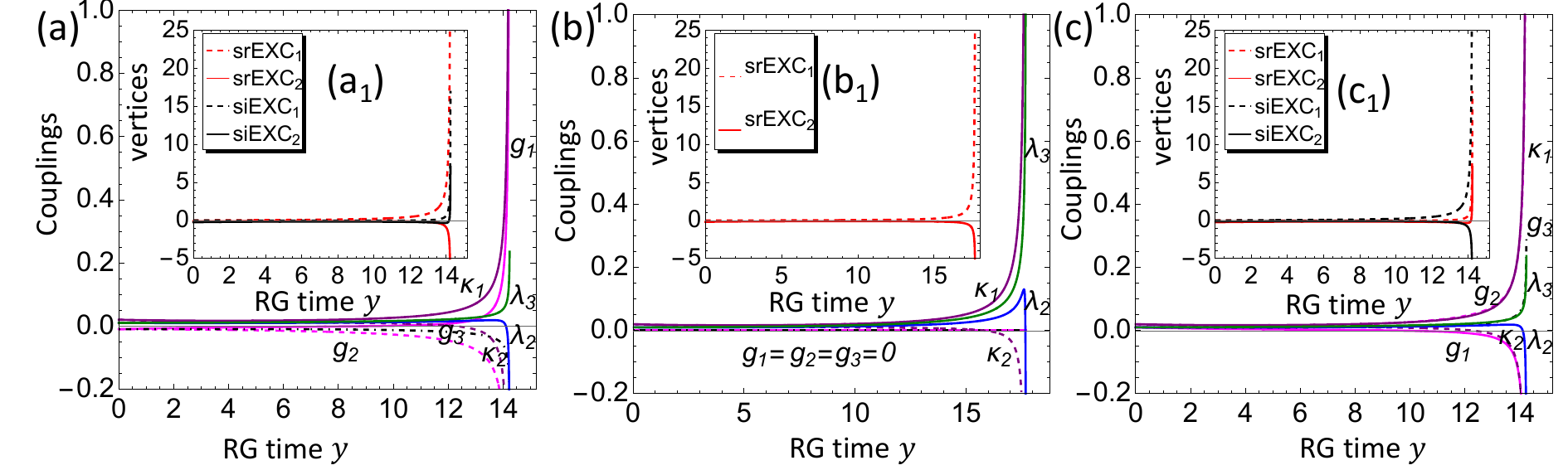}
\caption{RG flows of the coupling constants and corresponding vertices as functions of the RG time $y$ for $\lambda/\eta=1$, $\kappa/\eta=2$, and a fixed initial coupling $\eta=0.01$, with different initial values (a) $g=-0.01$, (b) $g=0$, and (c) $g=0.01$. The insets display the RG flows of the vertices for the corresponding ordered states.}
\label{fig:Fig4}
\end{figure*}

The situation for higher-order VHSs (HOVHSs)\cite{Shtyk2017electr,yuan2019magic,Isobe2019supermetal,classen2020,Efremov2019PRL,han2023enhanced,han2024robust}, however, becomes qualitatively different because the low-energy dispersion is much flatter and more anisotropic than that of ordinary saddle points. The enhanced singularity in the DOS changes the scaling structure of the susceptibilities from logarithmic to power-law behavior. In particular, two distinct classes of HOVHSs can be identified depending on whether the singular points are located at time-reversal-invariant momenta. For HOVHSs situated at time-reversal-invariant points, such as the $M$ points in hexagonal lattices, the dominant low-energy processes involve only zero-momentum particle-hole and particle-particle channels. In this case, both susceptibilities exhibit power-law divergences as $1/T^\alpha$\cite{Isobe2019supermetal} where the exponent $\alpha$ depends on the detailed structure of the higher-order saddle dispersion. Compared with the logarithmic enhancement in conventional VHS systems, the stronger algebraic divergence indicates a substantially increased tendency toward interaction-driven instabilities. By contrast, the HOVHSs considered in this work are located at the non-time-reversal-invariant valleys $K$ and $K'$. Owing to the valley structure, finite-momentum scattering processes connecting inequivalent valleys become equally important as intravalley processes. A remarkable feature is that all relevant particle-particle and particle-hole susceptibilities share the same infrared scaling behavior,
\begin{equation}
\Pi^{\alpha\beta}_{ph/pp}(0), \Pi^{\alpha\beta}_{ph/pp}({\bf Q}) \sim \frac{1}{T^{1/3}},
\end{equation}
with differences appearing only in the numerical prefactors determined by the corresponding scattering geometry in the conditions $\mu=0$ and $m=0$. Physically, this universal scaling originates from the singular low-energy phase space associated with the higher-order saddle dispersion near the  HOVHSs. For nonzero $\mu$ and $m$, the scaling is modified, and the susceptibilities acquire an explicit dependence on $\mu$ when the chemical potential becomes sufficiently large~\cite{wu2023pair}.

The fact that all channels diverge with the same power-law exponent has important consequences. Unlike conventional VHS systems, where logarithmic nesting enhancement often selectively favors density-wave orders over superconductivity, here no channel obtains a parametrically stronger divergence. Consequently, density-wave, valley-polarized, excitonic, and superconducting instabilities all become nearly degenerate at low energies, leading to an intrinsically strong competition among possible ordered states. The actual leading instability is therefore controlled not by the scaling exponent itself, but rather by the relative magnitudes of the prefactors and the microscopic interaction couplings. To characterize the relative enhancement of different scattering channels, we further introduce the following nesting parameters.

The identical power-law enhancement of different scattering channels implies a much stronger competition among possible ordered states than in conventional VHS systems. Moreover, we define the following nesting parameters:

\bea
&& d_{ph}^{Q} =\frac{\partial \Pi^{\pm,\pm}_{ph}({\bf Q};T)}{\partial y},d_{ph}^{\pm,Q} = \frac{\partial \Pi^{\pm,\mp}_{ph}({\bf Q};T)}{\partial y},\nonumber \\
&&d_{ph}^{\pm,0} = \frac{\partial\Pi^{\pm,\mp}_{ph}({\bf 0};T)}{\partial y},d_{pp}^{\pm,Q} =\frac{\partial\Pi^{\pm,\mp}_{pp}({\bf Q};T)}{\partial y}, \nonumber\\
&&d_{ph}^0 =\frac{\partial\Pi^{\pm,\pm}_{ph}({\bf Q};T)}{\partial y},d_{pp}^0 = \frac{\partial\Pi^{\pm,\pm}_{pp}({\bf 0},T)}{\partial y}.
\eea
and we also define $d_{pp}^{\pm,0}=\partial \Pi^{\pm,\mp}_{pp}({\bf 0},T)/\partial y$ where $y=\Pi^{\alpha\alpha}_{pp}({\bf Q},T)-\Pi^{\alpha\alpha}_{pp}({\bf Q},\Lambda)$ is the RG time. The $\Lambda$ is the ultraviolet energy cutoff. Since the Cooper susceptibility diverges as a power law at low temperatures, $y$ increases monotonically upon lowering the energy scale and therefore serves as a natural RG parameter. Above we already make the approximations $\Pi_{pp/ph}^{\alpha\beta}\approx\Pi_{pp/ph}^{\beta\alpha}$.

The identical power-law divergence of all relevant susceptibilities suggests that the system lies in a regime of strong competition between particle-particle and particle-hole channels. To identify the dominant ordering tendency beyond simple susceptibility analysis, a controlled RG treatment is required. To determine the leading instability associated with the twofold higher-order van Hove singularities, we employ the parquet RG approach,  which has proven to be a powerful and unbiased framework for studying competing orders in correlated electron systems with van Hove singularities. The RG treats particle-particle and particle-hole fluctuations on an equal footing, allowing different ordering tendencies to emerge naturally from the RG flow.

By systematically summing all one-loop diagrams, we obtain a closed set of coupled RG equations for the effective interactions,
\begin{equation}
\frac{d \phi_i}{d y}
=
\beta_{\phi_i}
\bigl(
\{\eta_i,\kappa_i,\lambda_i,g_i\}
\bigr),
\end{equation}
where $\phi=\eta,\kappa,\lambda,g$ collectively denote the four classes of interaction vertices introduced in \ref{sec:RGflow}. The explicit expressions of the corresponding $\beta$ functions are lengthy and are presented in the Appendix \ref{sec:RGflow}.


To investigate the leading instability of the system, we need to evaluate the corresponding susceptibility $\chi\equiv \partial^2\mathcal{Z}/(\partial\Delta^\dagger\partial\Delta)$ by introducing an infinitesimal testing vertex $\Delta$. The RG flow equations of testing vertices can be solved by decoupling into different channels with the corresponding vertex $V(y)$ based on the lattice symmetry. The main competing instabilities are shown in the Table \ref{tab:order_parameters}.

\begin{table}[t]
\caption{The main leading instabilities.  Here $\tau$ denotes the valley degree of freedom, while $\alpha$ labels the band. pp and ph represents the particle-particle and particle-hole channel, respectively.}
\label{tab:order_parameters}
\centering
\renewcommand{\arraystretch}{1.25}
\begin{tabular}{@{}l c l c l@{}}
\toprule
instability &  order parameter  & classification \\
\midrule
IVC &
$\mathcal I_{\alpha}\sim
\sum_{\sigma}\langle
c^\dagger_{K\alpha\sigma}c_{K^\prime\alpha\sigma}
\rangle$ &
 ph, inter-valley intra-band \\

EXC&
$\Phi_{\tau}\sim
\sum_{\sigma}\langle
c^\dagger_{\tau+\sigma}c_{\tau-\sigma}
\rangle$ &
ph,intra-valley inter-band  \\

SC$^{+}$ &
$\Delta_{\alpha}\sim
\langle c_{K\alpha}c_{K^\prime\alpha}\rangle$ &
pp,inter-valley intra-band\\

SC$^{-} $&
$\Delta_{\alpha}\sim
\langle c_{K\alpha}c_{K^\prime\bar{\alpha}}\rangle$ &
pp,inter-valley inter-band\\

PDW&
$\mathcal P_{\tau,\alpha}\sim
\langle c_{\tau\alpha}c_{\tau\bar{\alpha}}\rangle$ &
pp,intra-valley inter-band
 \\
\bottomrule
\end{tabular}
\end{table}
Importantly, the RG flows of coupling constants $\phi_i(y)$ generally diverge but their ratios keep finite in the vicinity of $y_c$, resulting in the so-called fixed trajectories or fixed rays. Along the fixed trajectories the coupling constant has the scaling form $\phi_i(y)=\frac{\Phi_i}{y_c-y}$ where $\Phi_i$ is a constant number. Inserting the scaling form, we can solve all of these fixed trajectories (FTs) and further determine their stability under small perturbations\cite{scammell2023chiral,han2023enhanced}.

As a consequence in the vicinity of a critical RG  time $y_c$, a susceptibility can be written as $\chi(y)\propto 1/(y_c-y)^{2\psi+1}$ with a coefficient $\psi$ , while the responsible vertex is $V(y)=\psi/(y_c-y)$. Therefore, the most positive divergent susceptibility $\chi$ or vertices $V$ indicates the dominant instability. The physical leading instability or phase is determined by the stable fixed trajectories. In \ref{sec:Competingorders}, one can find the details of this analysis.

\section{Competition between inter-valley coherence and superconductivity}
The structure of the RG flow is largely controlled by the relative magnitudes of the nesting parameters. In general, the leading instability is associated with the most strongly enhanced scattering channels, which are characterized by the largest nesting coefficients. At charge neutrality ($\mu/\Lambda=0$) and in the absence of a single-particle gap ($m/\Lambda=0$), we find that four nesting parameters dominate over all others,
\begin{equation}
d_{pp}^{0}\simeq
d_{pp}^{\pm,Q}\simeq
d_{ph}^{Q}\simeq
d_{ph}^{\pm,0}\simeq 3,
\end{equation}
whereas the remaining nesting coefficients are substantially smaller. This hierarchy indicates that both particle-particle and particle-hole fluctuations are simultaneously enhanced at low energies. Consequently, superconducting and excitonic channels compete on an equal footing, in sharp contrast to conventional van Hove systems where only a limited set of channels exhibit singular enhancement. From the structure of these dominant nesting processes, one may already anticipate that the leading instabilities should arise from intra-band inter-valley pairing, intra-valley inter-band pairing, inter-valley coherent (IVC) states, and excitonic orders. As shown below, the full numerical RG analysis confirms this expectation.

The resulting phase diagrams in the $(\lambda/\eta,\kappa/\eta)$ parameter space are presented in Fig.~\ref{fig:Fig2}(a$_1$--a$_3$) for several values of the band-umklapp interaction $g$. Throughout the calculation, we choose $\kappa_i=\kappa$, $\lambda_i=\lambda$, $\eta_i=\eta$, and $g_i=g$ as the initial conditions. A prominent feature of the phase diagram is the strong influence of the band-umklapp scattering. In the absence of the $g$ term, the system is predominantly driven toward the singlet inter-valley coherent state with opposite sign in the band space, denoted as sIVC$_-$ (see Eq. (\ref{eq:IVC})), over a wide region of parameter space. Once a finite band-umklapp interaction is introduced, however, the IVC phase is rapidly suppressed and superconducting phases emerge as the dominant instability. Remarkably, this tendency is independent of the sign of the initial band-umklapp coupling, indicating that band-umklapp processes provide a robust mechanism for promoting inter-valley Cooper pairing.

To further elucidate the competition between IVC order and superconductivity, we examine the RG evolution of representative interaction vertices in Fig.~\ref{fig:Fig3}. Fixing $\lambda/\eta=4$, $\kappa/\eta=1$, and $\eta=0.01$, we compare three different initial values of the band-umklapp interaction, namely $g=-0.01$, $0$, and $0.01$, corresponding to Fig.~\ref{fig:Fig3}(a), (b), and (c), respectively. In the absence of band-umklapp scattering, the couplings $\lambda_3(y)$ and $\kappa_1(y)$ diverge positively, whereas $\eta_1(y)$ and $\eta_3(y)$ flow toward large negative values as the RG scale approaches the critical value $y_c$. Since the growth of $\lambda_3$ and $\eta_3$ dominates over that of $\kappa_1$ and $\eta_1$, the corresponding susceptibility in the sIVC$_-$  channel develops the strongest divergence, identifying the singlet inter-valley coherent state as the leading instability.
The situation changes qualitatively once the band-umklapp interaction is turned on. As shown in Fig.~\ref{fig:Fig3}(a) and (c), the couplings $g_1(y)$ and $g_3(y)$ become the most rapidly diverging coupling constants and retain the sign of their initial values throughout the RG flow. Consequently, the leading instability is transferred from the IVC channel to a superconducting state as shown in Fig. \ref{fig:Fig3}(a$_1$), (b$_1$) and (c$_1$). For attractive band-umklapp coupling $g(0)<0$, the dominant order is identified as the singlet inter-valley superconducting state sSC$^{+}_{+}$, whereas for repulsive $g(0)>0$, the leading instability becomes singlet intra-band superconducting with the opposite sign in band space, denoted as sSC$^{+}_{-}$ (see Eq. (\ref{eq:SC})). These results demonstrate that band-umklapp scattering suppresses the growth of the IVC channel and enhances the inter-valley Cooper channel, thereby shifting the leading instability from inter-valley coherent order to superconductivity. 

A further stability analysis of the RG fixed trajectories (see Sec.~\ref{sec:FT}) reveals that the phases identified along the $g=0$ line in Figs.~\ref{fig:Fig2}(a$_2$) and (b$_2$) are unstable against perturbations in the band-umklapp coupling $g$. Although these phases characterize the dominant instabilities for the corresponding RG trajectories at $g=0$, they are not robust against a finite band-umklapp interaction. An arbitrarily small perturbation in the $g$ direction can drive the RG flow away from these trajectories toward stable trajectories associated with different ordered phases. Consequently, the phase boundaries and the leading instabilities near $g=0$ should be interpreted with this additional stability consideration in mind. This analysis highlights the crucial role of band-umklapp scattering not only in determining the dominant ordering tendencies but also in governing the stability of the RG trajectories themselves.

Particularly noteworthy is the emergence of the sSC$^{+}_{-}$ phase even when all bare interactions are repulsive, as shown in Fig.~\ref{fig:Fig3}(a$_3$). This observation suggests that the superconductivity is not driven by a conventional pairing glue in the BCS sense, but instead originates from an interaction-induced effective attraction generated through many-body fluctuations, reminiscent of the Kohn-Luttinger mechanism. Furthermore, owing to the power-law singularity associated with the higher-order van Hove points, the superconducting transition temperature obeys $T_c \sim 1/(1+d y_c)^3$ where $d>0$ is a nonuniversal constant determined by microscopic details. This algebraic dependence is substantially stronger than the exponential scaling $T_c\sim e^{-y_c/v_0}$ in ordinary BCS theory and the stretched-exponential behavior $T_c\sim e^{-\sqrt{y_c/v_0}}$ characteristic of conventional VHSs. Similar power-law enhancements are also found for the intra-valley and inter-valley excitonic instabilities. We emphasize that these results are derived within a weak-coupling framework and therefore may not directly extend to the strong-coupling regime.

\section{Emergence of excitonic instabilities}
Besides superconductivity, the particle-hole channel also hosts a variety of excitonic instabilities owing to the strong enhancement of particle-hole susceptibilities near the twofold HOVHSs. As shown in Fig.~\ref{fig:Fig2}, excitonic phases occupy a substantial portion of the weak-coupling phase diagram, demonstrating that particle-hole fluctuations remain highly competitive even in the presence of strongly divergent Cooper channels. This behavior is a direct consequence of the unique property of the present system, namely that particle-particle and particle-hole susceptibilities exhibit identical power-law scaling at low temperatures.

As shown in Fig.~\ref{fig:Fig2}(a$_1$--a$_3$), the excitonic phases are primarily stabilized by the inter-band backward-scattering interaction $\kappa$ in the presence of repulsive intra-band interactions ($\eta>0$). Depending on the sign of $\kappa$, two distinct classes of excitonic order are realized. For attractive inter-band backward scattering ($\kappa<0$), the particle-hole channel is strongly enhanced and readily overcomes the competing band-forward interaction $\lambda$, driving the system into the spin-singlet real exciton $\mathrm{srEXC}_2$ or spin-singlet imaginary exciton $\mathrm{siEXC}_2$ phase over a wide parameter regime (see Eq. (\ref{eq:exciton})). Physically, the attractive $\kappa$ interaction promotes the coherent formation of electron-hole pairs between different bands, thereby stabilizing a robust intravalley excitonic condensate. The situation changes qualitatively for repulsive inter-band backward scattering ($\kappa>0$). In this regime, excitonic ordering is no longer solely favored by the $\kappa$ interaction but instead emerges only when the backward-scattering strength becomes comparable to the competing band-forward interaction $\lambda$. Consequently, the excitonic phases are confined to a much narrower region of the phase diagram, reflecting the enhanced competition among different particle-hole scattering channels.

A particularly intriguing feature arises upon introducing the band-umklapp interaction. Although band-umklapp scattering primarily promotes inter-valley superconductivity, it also significantly reshapes the excitonic sector. Figure~\ref{fig:Fig4}(a) shows the RG flows of $g_{1}$, $g_{2}$, and $g_{3}$ for an initially attractive band-umklapp interaction ($g<0$). As the RG flow approaches the critical scale, $g_1(y)$ gradually changes sign and eventually diverges to positive values, whereas $g_2(y)$ and $g_3(y)$ flow toward negative divergences. More remarkably, as illustrated in Figs.~\ref{fig:Fig4}(c), a repulsive band-umklapp interaction ($g>0$) stabilizes the $\mathrm{siEXC}_1$ phase. These results demonstrate that band-umklapp scattering not only couples the two valleys in the Cooper channel but also qualitatively modifies the excitonic sector by changing the relative stability of different excitonic channels. Consequently, the leading excitonic instability evolves from the $\mathrm{srEXC}_1$ phase to the $\mathrm{siEXC}_1$ phase as the band-umklapp interaction changes sign.

\section{Conclusions and Discussions}\label{conclusion}
In summary, we have systematically investigated the competing electronic instabilities in hexagonal systems hosting twofold higher-order van Hove singularities using the parquet RG method. Owing to the power-law divergent density of states, both particle-particle and particle-hole susceptibilities exhibit identical low-temperature power-law scaling, placing superconducting and excitonic fluctuations on an equal footing.

Our RG analysis reveals a rich weak-coupling phase diagram containing inter-valley coherent states, excitonic orders, and inter-valley superconductivity. We show that the leading instability is governed by the hierarchy of nesting parameters, while band-umklapp scattering plays a decisive role in suppressing inter-valley coherence and promoting superconductivity. Furthermore, we identify robust excitonic phases driven by inter-band backward scattering and demonstrate that repulsive band-umklapp interactions can stabilize an excitonic state. Furthermore, our stability analysis reveals that the superconducting and excitonic states remain stable over broad regions of parameter space.

These results establish twofold higher-order van Hove singularities as a unique platform where particle-hole and particle-particle instabilities compete on an equal footing, giving rise to diverse correlated phases. Our findings highlight the rich interplay between superconductivity and excitonic order in multivalley systems and provide experimentally relevant insights for engineering interaction-driven quantum phases in hexagonal materials hosting higher-order van Hove singularities.


\section{Acknowledgments}

We acknowledge the supports from National Natural Science Foundation of China (Grant No. 12404162). X.W. is supported by the National Key R\&D Program of China (Grant No. 2023YFA1407300) and the National Natural Science Foundation of China (Grants No. 12574151, 12447103 and 12447101).
\section{Appendix}

\subsection{RG flow equations}\label{sec:RGflow}
\begin{figure*}[ht]
\includegraphics[width=0.99\textwidth]{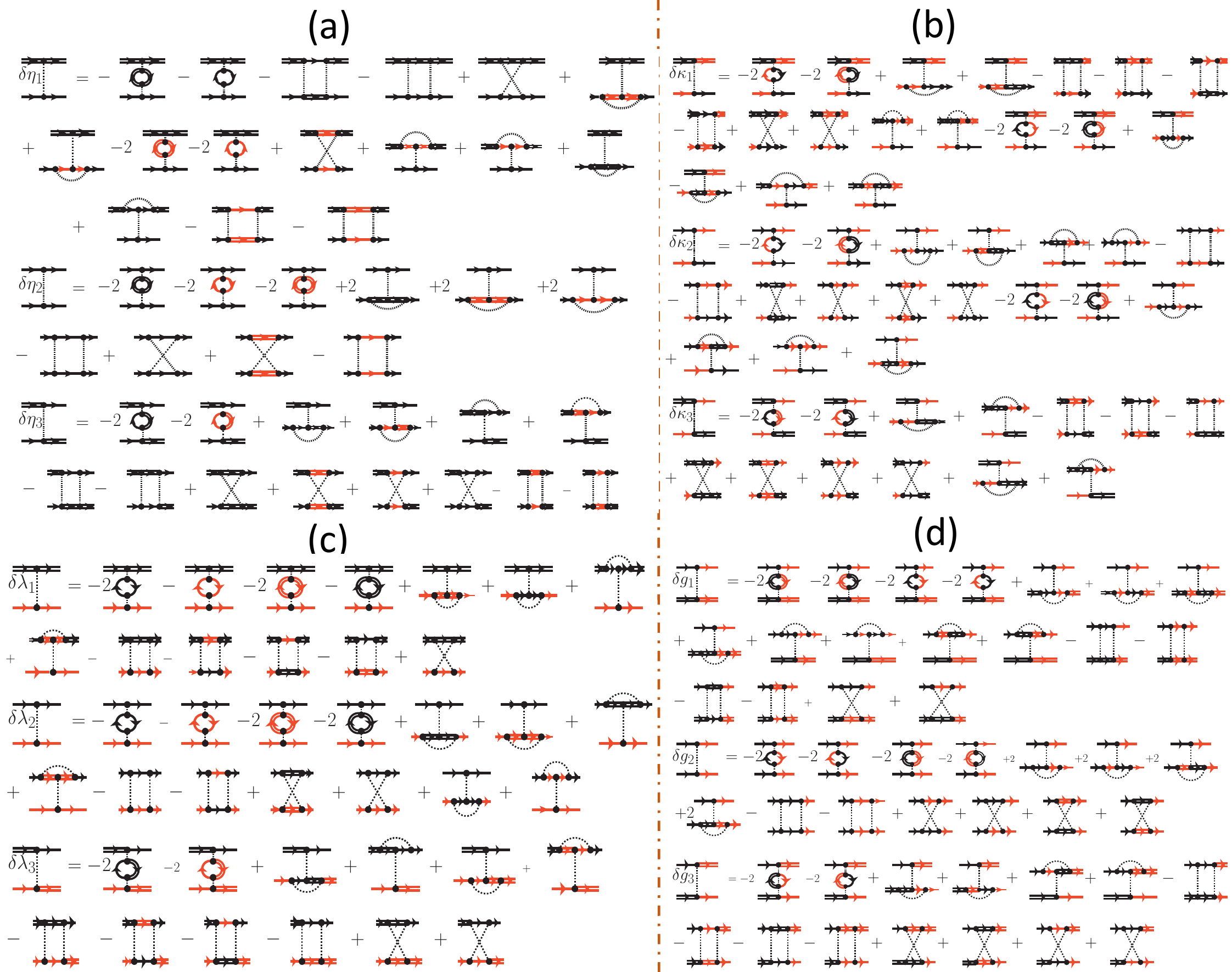}
\caption{Feynman diagrams for one-loop corrections to intraband (a), interband backward (b), interband forward (c), and interband umklapp
(d) scattering, including dominant susceptibilities. Line colors denote bands; double/single lines denote valleys.}
\label{fig:append_RG}
\end{figure*}

As depicted in Fig. \ref{fig:append_RG}, the fermions in different bands are denoted by different colors, and fermions in different valleys are represented by double or single line; Straightforwardly, we obtain the RG flow equations after summing over all one-loop corrections:
\bea\label{Eq: RG}
&&\frac{d \eta_1}{d y}=d_{ph}^0 (-2 \eta_1 \eta_2 +2 \eta_2 \eta_3+2\lambda_2 \kappa_3 +2\lambda_1 \kappa_2 -4\lambda_1 \lambda_2)\nonumber \\
&&+d_{ph}^{Q} (\eta_1^2+\kappa_1^2)-d_{pp}^0 (\eta_1^2+\eta_3^2)-d_{pp}^0 \delta_{m,0}(g_1^2 +g_3^2), \\
&& \frac{d \eta_2}{d y}=d_{ph}^0 (-2 \eta_1^2 +2 \eta_1 \eta_3+\eta_2^2+\eta_3^2 -2\lambda_1^2 -2\lambda_2^2\nonumber \\
&&+2\lambda_2\kappa_2+2\lambda_1\kappa_3+\kappa_2^2+\kappa_3^2)-\eta_2^2-\delta_{m,0}g_2^2,  \\
&& \frac{d \eta_3}{d y}=d_{ph}^Q (-2 \eta_3^2 +2 \eta_1 \eta_3-2\lambda_3^2+2\lambda_3\kappa_1)+d_{ph}^0 (\nonumber \\
&&2\eta_2\eta_3-2\eta_1\eta_3)-d_{pp}^0(2\eta_1\eta_3)- d_{pp}^0 \delta_{m,0}(2g_1 g_2),
\eea
\bea
&& \frac{d \kappa_1}{d y}= d_{ph}^{\pm,0} (-4\kappa_1\kappa_2+2\kappa_1\lambda_2+2\kappa_2\lambda_3)+d_{ph}^Q(2\eta_1\kappa_1)\nonumber \\
&& -d_{pp}^{\pm,0}(2\kappa_1\lambda_1+2\kappa_3\lambda_3)+d_{ph}^{\pm,0} \delta_{m,0}(-2 g_1 g_2+2g_2 g_3), \\
&& \frac{d \kappa_2}{d y}= d_{ph}^{\pm,0} (-2\kappa_1^2-2\kappa_2^2+2\kappa_2\lambda_2+2\kappa_1\lambda_3)+d_{ph}^0(2\eta_2\kappa_2\nonumber \\
&&+2\eta_3 \kappa_3)-d_{pp}^{\pm,Q}(2\kappa_2\lambda_2)+d_{ph}^{\pm,0} \delta_{m,0}(-2 g_1^2+2g_1 g_3), \\
&&\frac{d \kappa_3}{d y}= d_{ph}^{\pm,Q}(-2\kappa_3^2+2\kappa_3\lambda_1)+d_{ph}^0(2\eta_2\kappa_3+2\eta_3\kappa_2)\nonumber \\
&&-d_{pp}^{\pm,0} (2\kappa_3\lambda_1+2\kappa_1 \lambda_3)+d_{ph}^{\pm,Q}\delta_{m,0} (-2 g_3^2+2g_1 g_3),
\eea
\bea
&& \frac{d\lambda_1}{d y}=d_{ph}^0(-4\eta_1\lambda_2-2\eta_2\lambda_1+2\eta_1\kappa_2+2\eta_3\lambda_2)+d_{ph}^{\pm,Q}\lambda_1^2\nonumber \\
&&-d_{pp}^{\pm,0} (\lambda_1^2+\lambda_3^2+\kappa_1^2+\kappa_3^2), \\
&&\frac{d \lambda_2}{d y}=d_{ph}^0(-4\eta_1\lambda_1-2\eta_2\lambda_2+2\eta_1\kappa_3+2\eta_2\kappa_2+2\eta_3 \lambda_1)\nonumber \\
&&+d_{ph}^{\pm,0}(\lambda_2^2+\lambda_3^2)-d_{pp}^{\pm,Q}(\lambda_2^2+\kappa_2^2), \\
&&\frac{d \lambda_3}{d y}=d_{ph}^Q(-4\eta_3\lambda_3+2\eta_3\kappa_1+2\eta_1\lambda_3) +\nonumber \\
&&d_{ph}^{\pm,0} (2\lambda_2\lambda_3) - d_{pp}^{\pm,0} (2\lambda_1\lambda_3+2\kappa_1\kappa_3),
\eea
\bea
&&\frac{d g_1} {d y}=d_{ph}^{\pm,0} (-4 g_1\kappa_2-2g_2 \kappa_1+2g_3\kappa_2+2g_2\lambda_3 \nonumber \\
&&+2g_1\lambda_2)-d_{pp}^{0}(2\eta_1 g_1+2\eta_3 g_3) +d_{ph}^{\pm,Q}(2g_1\lambda_1),\\
&&\frac{d g_2} {d y}=d_{ph}^{\pm,0} (-4 g_1\kappa_1-2g_2 \kappa_2+2g_3\kappa_1+2g_2\lambda_2 \nonumber \\
&&+2g_1\lambda_3)-(2\eta_2 g_2) +d_{ph}^{\pm,0}(2g_2\lambda_2+2g_3\lambda_3),\\
&&\frac{d g_3} {d y}=d_{ph}^{\pm,0} (-4 g_3\kappa_3+2g_3 \lambda_1+2g_1\kappa_3)-d_{pp}^{0}(2\eta_3 g_1\nonumber \\
&&+2\eta_1 g_3) +d_{ph}^{\pm,0}(2g_3\lambda_2+2g_2\lambda_3).
\eea

\subsection{Competing instabilities}\label{sec:Competingorders}
(1) The testing vertex for uniform charge orders is $H_{\mathcal{C}}=\mathcal{C}_{\tau\alpha}({ 0}) \hat{c}^{\dagger}_{\tau\alpha} \hat{c}_{\tau\alpha}+\text{H.c.}$ and the corresponding RG flow equations are
\bea
\frac{d\hat{\mathcal{C}}}{d y}=d_{ph}^{0}\left[\begin{array}{cccc}
-\eta_2 & \eta_3-2\eta_1 & \kappa_2-2\lambda_2 & \kappa_3-2\lambda_1 \\
 \eta_3-2\eta_1 & -\eta_2 & \kappa_3-2\lambda_1 &\kappa_2-2\lambda_2  \\
\kappa_2-2\lambda_2 & \kappa_3-2\lambda_1 & -\eta_2 & \eta_3-2\eta_1  \\
\kappa_3-2\lambda_1 & \kappa_2-2\lambda_2 &\eta_3-2\eta_1 &-\eta_2 \\
\end{array}\right] \hat{\mathcal{C}}, \nonumber \\
\eea
where $\hat{\mathcal{C}}^T=\left[\mathcal{C}_{{\bf K}+}({ 0}),\mathcal{C}_{{\bf K}^\prime+}({ 0}),\mathcal{C}_{{\bf K}-}({ 0}),\mathcal{C}_{{\bf K}^\prime+}({ 0})\right]$. It can be decoupled into different channels with eigenvalues
\begin{align}
&V_{n_c}=d_{ph}^0\big(-2\eta_1-\eta_2+\eta_3+\kappa_2+\kappa_3-2\lambda_1-2\lambda_2\big),\\
&V_{n_v}=d_{ph}^0\big(2\eta_1-\eta_2-\eta_3+\kappa_2-\kappa_3+2\lambda_1-2\lambda_2\big),\\
&V_{n_{vb}}=d_{ph}^0\big(2\eta_1-\eta_2-\eta_3-\kappa_2+\kappa_3-2\lambda_1+2\lambda_2\big),\\
&V_{n_{b}}=d_{ph}^0\big(-2\eta_1-\eta_2+\eta_3-\kappa_2-\kappa_3+2\lambda_1+2\lambda_2\big).
\end{align}
 and their eigenstates in the valley and band space are
\bea
&\mathcal{E}_{n_c}=\frac{1}{2}\left[1,1,1,1\right], \mathcal{E}_{n_v}=\frac{1}{2}\left[-1,1,-1,1\right], \\
&\mathcal{E}_{n_{vb}}=\frac{1}{2}\left[1,-1,-1,1\right], \mathcal{E}_{n_b}=\frac{1}{2}\left[-1,-1,1,1\right].
\eea

(2) The testing vertex for uniform ferromagnetic order is $H_{\mathcal{F}}=\mathcal{F}_{\tau\alpha}(0) (\hat{c}^{\dagger}_{\tau\alpha\uparrow} \hat{c}_{\tau\alpha\uparrow}-\hat{c}^{\dagger}_{\tau\alpha\downarrow} \hat{c}_{\tau\alpha\downarrow})+\text{H.c.}$,
\bea
\frac{d\hat{\mathcal{F}}}{d y}=d_{ph}^{0}\left[\begin{array}{cccc}
\eta_2 & \eta_3 & \kappa_2 & \kappa_3 \\
 \eta_3 & \eta_2 & \kappa_3 &\kappa_2  \\
\kappa_2 & \kappa_3 & \eta_2 & \eta_3  \\
\kappa_3 & \kappa_2&\eta_3 &\eta_2 \\
\end{array}\right]\hat{\mathcal{F}},
\eea
where $\hat{\mathcal{F}}^T=\left[\mathcal{F}_{{\bf K}+}({ 0}),\mathcal{F}_{{\bf K}^\prime+}({ 0}),\mathcal{F}_{{\bf K}-}({ 0}),\mathcal{F}_{{\bf K}^\prime+}({ 0})\right]$. We decouple it into different channels with eigenvalues
\bea
&V_{\mathrm{FM}_c}=d_{ph}^0(\eta_2+\eta_3+\kappa_2+\kappa_3),\\
&V_{\mathrm{FM}_v}=d_{ph}^0(\eta_2-\eta_3+\kappa_2-\kappa_3), \\
&V_{\mathrm{FM}_{vb}}=d_{ph}^0(\eta_2-\eta_3-\kappa_2+\kappa_3),\\
&V_{\mathrm{FM}_{b}}=d_{ph}^0(\eta_2+\eta_3-\kappa_2-\kappa_3).
\eea 
and their corresponding eigenstates are
\bea
&\mathcal{E}_{\mathrm{FM}_c}=\frac{1}{2}\left[1,1,1,1\right], \mathcal{E}_{FM_v}=\frac{1}{2}\left[-1,1,-1,1\right],\\
&\mathcal{E}_{\mathrm{FM}_{vb}}=\frac{1}{2}\left[1,-1,-1,1\right], \mathcal{E}_{FM_b}=\frac{1}{2}\left[-1,-1,1,1\right].
\eea

(3) The testing vertex for inter-valley coherent state is $H_{IVC}=\mathcal{I}_{\alpha}\hat{c}^{\dagger}_{K\alpha} \hat{c}_{K^{\prime}\alpha}+\text{H.c.}$,
\bea
\frac{d \hat{\mathcal{I}}}{d y}=d_{ph}^{Q}\left[\begin{array}{cc}
\eta_1-2\eta_3  & \kappa_1-2\lambda_3  \\
\kappa_1-2\lambda_3 &\eta_1-2\eta_3 \\
\end{array}\right] \hat{\mathcal{I}},
\eea
where $\hat{\mathcal{I}}^T=[\mathcal{I}_+,\mathcal{I}_-]$, we decouple it into different channels with eigenvalues
\bea\label{eq:IVC}
&V_{\mathrm{sIVC}_+}=d_{ph}^Q\big(\eta_1-2\eta_3+\kappa_1-2\lambda_3\big),\\
&V_{\mathrm{sIVC}_-}=d_{ph}^Q\big(\eta_1-2\eta_3-\kappa_1+2\lambda_3\big).
\eea
 and their eigenvalues in the band space,
\bea
\mathcal{E}_{\mathrm{sIVC}_+}=\frac{1}{\sqrt{2}}\left[1,1\right], \mathcal{E}_{\mathrm{sIVC}_-}=\frac{1}{\sqrt{2}}\left[-1,1\right].
\eea
which is band-balanced or band-polarized IVC state respectively.

(4) The testing vertex for ferromagnetic IVC is $H_{tIVC}=\mathcal{I}_{t,\alpha}\left(\hat{c}^{\dagger}_{K\alpha\uparrow} \hat{c}_{K^{\prime}\alpha\uparrow}-\hat{c}^{\dagger}_{K\alpha\downarrow} \hat{c}_{K^{\prime}\alpha\downarrow}\right)+\text{H.c.}$,
\bea
\frac{d\hat{\mathcal{I}}_t}{d y}=d_{ph}^{Q}\left[\begin{array}{cc}
\eta_1 & \kappa_1 \\
\kappa_1  & \eta_1 \\
\end{array}\right] \hat{\mathcal{I}}_t,
\eea
where $\hat{\mathcal{I}}_t=\left[\mathcal{I}_{t,+},\mathcal{I}_{t,-}\right]$, we decouple it into different channels with eigenvalues
\bea
V_{\mathrm{tIVC}_-}=d_{ph}^Q (\eta_1-\kappa_1),\quad V_{\mathrm{tIVC}_+}=d_{ph}^Q (\eta_1+\kappa_1),
\eea
and eigenvalues in the band space
\bea
\mathcal{E}_{\mathrm{tIVC}_-}=\frac{1}{\sqrt{2}}\left[-1,1\right], \mathcal{E}_{\mathrm{tIVC}_+}=\frac{1}{\sqrt{2}}\left[1,1\right].
\eea
which is band-polarized or band-balanced spin-polarized IVC state respectively.

(5)The testing vertex for excitonic order is $H_{EXC}=\Phi^{c}_{\tau}\hat{c}^{\dagger}_{\tau +} \hat{c}_{\tau -}+\text{H.c.}$, 
 
 \quad (5.1) In the absence of inter-band umklapp scattering $g$-term
\bea
\frac{d}{d y}\left[\begin{array}{c}
\Phi^{c}_{{\bf K}}({ 0})  \\
\Phi^{c}_{{\bf K^{\prime}}}({ 0}) \\
\end{array}\right]=d_{ph}^{\pm,0}\left[\begin{array}{cccc}
\lambda_2-2\kappa_2 & \lambda_3-2\kappa_1 \\
 \lambda_3-2\kappa_1 & \lambda_2-2\kappa_2 \\
\end{array}\right] \left[\begin{array}{c}
\Phi^{c}_{{\bf K}}({0})  \\
\Phi^{c}_{{\bf K^{\prime}}}({0}) \\
\end{array}\right],
\eea
the corresponding eigenvalues for decoupled channels are ,
\bea
&&V_{\mathrm{sEXC}_1}=d_{ph}^{\pm,0}(2\kappa_1-2\kappa_2+\lambda_2-\lambda_3),\\
&&V_{\mathrm{sEXC}_2}=d_{ph}^{\pm,0}(-2\kappa_1-2\kappa_2+\lambda_2+\lambda_3),
\eea
and eigenvalues are
\bea
\mathcal{E}_{\mathrm{sEXC}_1}=\frac{1}{\sqrt{2}}\left[-1,1\right],\mathcal{E}_{\mathrm{sEXC}_2}=\frac{1}{\sqrt{2}}\left[1,1\right]
\eea
which is valley-polarized or valley-balanced charge exciton order.

 \quad (5.2) With the inter-band umklapp scattering $g$-term \label{eq:exciton}
 In the absence of $g$-term, $\Phi^{c}_{\tau}(0)$ will couple with conjugate term $\Phi^{c*}_{\tau }(0)$
\bea\label{eq:exciton}
&\frac{d\hat{\Phi^c}}{d y}=\nonumber \\
&d_{ph}^{\pm,0}\left[\begin{array}{cccc}
\lambda_2-2\kappa_2 & \lambda_3-2\kappa_1 & -g_2 & g_3-2g_1 \\
 \lambda_3-2\kappa_1 & \lambda_2-2\kappa_2 & g_3-2g_1 &-g_2  \\
-g_2 & g_3-2g_1 & \lambda_2-2\kappa_2 & \lambda_3-2\kappa_1  \\
g_3-2g_1 & -g_2 &\lambda_3-2\kappa_1 &\lambda_2-2\kappa_2 \\
\end{array}\right] \hat{\Phi^c},\nonumber \\
\eea
where $\hat{\Phi^c}^T=[\Phi^{c}_{K},\Phi^{c}_{K^\prime},(\Phi^{c}_{K})^*,(\Phi^{c}_{K^\prime})^*]$then the excitonic orders can be decoupled into several channels with eigenvalues 
\bea
&V_{\mathrm{srEXC}_1}=d_{ph}^{\pm,0}(2g_1-g_2-g_3+2\kappa_1\nonumber \\
&-2\kappa_2+\lambda_2-\lambda_3),\\
&V_{\mathrm{srEXC}_2}=d_{ph}^{\pm,0}(-2g_1-g_2+g_3-2\kappa_1\nonumber \\
&-2\kappa_2+\lambda_2+\lambda_3),\\ 
&V_{\mathrm{siEXC}_1}=d_{ph}^{\pm,0}(-2g_1+g_2+g_3+2\kappa_1\nonumber \\
&-2\kappa_2+\lambda_2-\lambda_3),  \\ 
&V_{\mathrm{siEXC}_2}=d_{ph}^{\pm,0}(2g_1+g_2-g_3-2\kappa_1\nonumber \\
&-2\kappa_2+\lambda_2+\lambda_3),
\eea
with eigenstates,
\bea
&\mathcal{E}_{\mathrm{srEXC}_1}=\frac{1}{2}\left[1,-1,1,-1\right],\\
&\mathcal{E}_{\mathrm{srEXC}_2}=\frac{1}{2}\left[1,1,1,1\right],\\
&\mathcal{E}_{\mathrm{siEXC}_1}=\frac{1}{2}\left[1,1,-1,-1\right],\\
&\mathcal{E}_{\mathrm{siEXC}_2}=\frac{1}{2}\left[1,-1,-1,1\right],
\eea

(6) The testing vertex for ferromagnetic exciton order is $H_{tEXC}=\Phi^{t}_{\tau\alpha} \hat{c}^{\dagger}_{\tau\alpha} \hat{c}_{\tau\bar{\alpha}}$
\bea
\frac{d\hat{\Phi}^F}{d y}=d_{ph}^{\pm,0}\left[\begin{array}{cccc}
\lambda_2 & \lambda_3 & g_2 & g_3 \\
 \lambda_3 & \lambda_2 & g_3 &g_2  \\
g_2 & g_3 & \lambda_2 & \lambda_3 \\
g_3& g_2 &\lambda_3 &\lambda_2 \\
\end{array}\right] \hat{\Phi^F},
\eea
the diagonal vertex are,
\bea
&&V_{\mathrm{tEXC}_1}=d_{ph}^{\pm,0}(g_2-g_3+\lambda_2-\lambda_3),\\
&&V_{\mathrm{tEXC}_2}=d_{ph}^{\pm,0}(-g_2+g_3+\lambda_2-\lambda_3), \\
&&V_{\mathrm{tEXC}_3}=d_{ph}^{\pm,0}(-g_2-g_3+\lambda_2+\lambda_3),\\
&&V_{\mathrm{tEXC}_4}=d_{ph}^{\pm,0}(g_2+g_3+\lambda_2+\lambda_3),
\eea
and eigenvalues in the absence of $g$ are
\bea
&&\mathcal{E}_{\mathrm{tEXC}_1}=\frac{1}{\sqrt{2}}\left[0,0,-1,1\right],\mathcal{E}_{\mathrm{tEXC}_2}=\frac{1}{\sqrt{2}}\left[-1,1,0,0\right],\nonumber \\\\
&&\mathcal{E}_{\mathrm{tEXC}_3}=\frac{1}{\sqrt{2}}\left[0,0,1,1\right],\mathcal{E}_{\mathrm{tEXC}_4}=\frac{1}{\sqrt{2}}\left[1,1,0,0\right],
\eea
and eigenvalues with $g$ are
\bea
&&\mathcal{E}_{\mathrm{tEXC}_1}=\frac{1}{2}\left[-1,1,-1,1\right],\mathcal{E}_{\mathrm{tEXC}_2}=\frac{1}{2}\left[1,-1,-1,1\right],\nonumber \\\\
&&\mathcal{E}_{\mathrm{tEXC}_3}=\frac{1}{2}\left[-1,-1,1,1\right],\mathcal{E}_{\mathrm{tEXC}_4}=\frac{1}{2}\left[1,1,1,1\right].
\eea

(7) The testing vertex for charge excitonic density wave $H_{EDW}=\Phi^{c}_{\alpha}\hat{c}^{\dagger}_{K\alpha} \hat{c}_{K^\prime\bar{\alpha}}+\text{H.c.}$. The corresponding RG flow equation is
\bea
\frac{d}{d y}\left[\begin{array}{c}
\Phi^{c}_{+}({Q})  \\
\Phi^{c}_{-}({Q}) \\
\end{array}\right]=d_{ph}^{\pm,Q}\left[\begin{array}{cc}
\lambda_1-2\kappa_3  & g_1-2g_3 \\
g_1-2g_3 &  \lambda_1-2\kappa_3  \\
\end{array}\right] \left[\begin{array}{c}
\Phi^{c}_{+}({Q})  \\
\Phi^{c}_{-}({Q}) \\
\end{array}\right],\nonumber \\
\eea
which can be decoupled into two channels with eigenvalues
\bea
&&V_{\mathrm{sEDW}_+}=d_{ph}^{\pm,Q}(g_1-2g_3+\lambda_1-2\kappa_3), \\
&&V_{\mathrm{sEDW}_-}=d_{ph}^{\pm,Q}(-g_1+2g_3+\lambda_1-2\kappa_3), 
\eea
with eigenstates
\bea
&&g_i=0: degenerate \quad \left[1,0\right] /\left[0,1\right], \\
&&g_i\neq 0:\mathcal{E}_{\mathrm{sEDW}_+}=\frac{1}{\sqrt{2}}\left[1,1\right],\mathcal{E}_{\mathrm{sEDW}_-}=\frac{1}{\sqrt{2}}\left[-1,1\right].\nonumber \\
\eea

(8) The testing vertex for ferromagnetic excitonic density wave $H_{tEDW}=\Phi^{F}_{\alpha} \hat{c}^{\dagger}_{K\alpha}(\hat{\bf s}) \hat{c}_{K^{\prime}\bar{\alpha}}$+\text{H.c.}, and RG flow equations are
\bea
\frac{d}{d y}\left[\begin{array}{c}
\Phi^{t}_{+}({Q})  \\
\Phi^{t}_{-}({Q}) \\
\end{array}\right]=d_{ph}^{\pm,Q}\left[\begin{array}{cc}
\lambda_1 & g_1 \\
g_1 &  \lambda_1   \\
\end{array}\right] \left[\begin{array}{c}
\Phi^{t}_{+}({Q})  \\
\Phi^{t}_{-}({Q}) \\
\end{array}\right],
\eea
which are diagonalized into two channels with eigenvalues
\bea
&&V_{\mathrm{tEDW}_-}=d_{ph}^{\pm,Q}(\lambda_1-g_1), \\
&&V_{\mathrm{tEDW}_+}=d_{ph}^{\pm,Q}(g_1+\lambda_1), 
\eea
and the corresponding eigenstates are:
\bea
&&g_i=0: \mathcal{E}_{\mathrm{tEDW}_-} \left[1,0\right],\mathcal{E}_{\mathrm{tEDW}_+}=\left[0,1\right], \\
&&g_i\neq 0:\mathcal{E}_{\mathrm{tEDW}_-}=\frac{1}{\sqrt{2}}\left[-1,1\right],\mathcal{E}_{\mathrm{tEDW}_+}=\frac{1}{\sqrt{2}}\left[1,1\right].\nonumber \\
\eea

(9) The testing vertex for intra-band singlet/triplet pair density wave $H_{PDW^+}=\mathcal{P}^{\mu,+}_{\tau\alpha}\left(\hat{c}_{\tau\alpha\uparrow}\hat{c}_{\tau\alpha\downarrow}\mp\hat{c}_{\tau\alpha\downarrow}\hat{c}_{\tau\alpha\uparrow}\right)$,
\bea
\frac{d}{d y}\left[\begin{array}{c}
\mathcal{P}^{\mu,+}_{\tau+} \\
\mathcal{P}^{\mu,+}_{\tau-} \\
\end{array}\right]=-\left[\begin{array}{cc}
\eta_2  & g_2\\
g_2 &  \eta_2  \\
\end{array}\right] \left[\begin{array}{c}
\mathcal{P}^{\mu,+}_{\tau+} \\
\mathcal{P}^{\mu,+}_{\tau-} \\
\end{array}\right],
\eea
which be decoupled into two channels with eigenvalues
\bea
&&V_{\mathrm{PDW}^+_-}=-(\eta_2-g_2), V_{\mathrm{PDW}^+_+}=-(g_2+\eta_2), 
\eea
and the corresponding eigenstates read,
\bea
&&g_i=0:\mathcal{E}_{\mathrm{PDW}^+_-}=\left[1,0\right], \mathcal{E}_{\mathrm{PDW}^+_+}=\left[0,1\right]\\
&&g_i\neq 0:\mathcal{E}_{\mathrm{PDW}^+_-}=\frac{1}{\sqrt{2}}\left[-1,1\right],\mathcal{E}_{\mathrm{PDW}^+_+}=\frac{1}{\sqrt{2}}\left[1,1\right].\nonumber \\
\eea
(10) The testing vertex for inter-band singlet pair density wave $H_{sPDW^-}=\mathcal{P}^{s,-}_{\tau}\left(\hat{c}_{\tau+\uparrow} \hat{c}_{\tau-\downarrow}-\hat{c}_{\tau+\downarrow} \hat{c}_{\tau-\uparrow}\right)$,
\bea
\frac{d \mathcal{P}^{s,-}_{\tau}}{d y}=-d_{pp}^{\pm,Q}
(\lambda_2+\kappa_2) \mathcal{P}^{s,-}_{\tau},
\eea
then the eigenvalue is
\bea
&&V_{\mathrm{sPDW}^{-}}=-d_{pp}^{\pm,Q}(\lambda_2+\kappa_2), 
\eea

(11) The testing vertex for inter-band triplet pair density $\mathcal{P}^{t,-}_{\tau}\left(\hat{c}_{\tau+\uparrow} \hat{c}_{\tau-\downarrow}+\hat{c}_{\tau+\downarrow} \hat{c}_{\tau-\uparrow}\right)$,
\bea
\frac{d \mathcal{P}^{t,-}_{\tau} }{d y}=-d_{pp}^{\pm,Q}
(\lambda_2-\kappa_2 )\mathcal{P}^{t,-}_{\tau} ,
\eea
then the corresponding vertex is,
\bea
&&V_{\mathrm{tPDW}^{-}}=-d_{pp}^{\pm,Q}(\lambda_2-\kappa_2), 
\eea

(12) The testing vertex for intra-band singlet superconductivity is $H_{sSC^+}=\Delta^{s,+}_{\alpha}\left(\hat{c}_{{\bf K}\alpha\uparrow}\hat{c}_{{\bf K^{\prime}}\alpha\downarrow}-\hat{c}_{{\bf K}\alpha\downarrow}\hat{c}_{{\bf K^{\prime}}\alpha\uparrow}\right)$,
\bea
\frac{d}{d y}\left[\begin{array}{c}
\Delta^{s,+}_{+} \\
\Delta^{s,+}_{-} \\
\end{array}\right]=-d_{pp}^{0}\left[\begin{array}{cc}
\eta_1+\eta_3 & g_1+g_3  \\
g_1+g_3  & \eta_1+\eta_3  \\
\end{array}\right] \left[\begin{array}{c}
\Delta^{s,+}_{+} \\
\Delta^{s,+}_{-} \\
\end{array}\right],
\eea
which be decoupled into two channels with eigenvalues,
\bea\label{eq:SC}
&&V_{\mathrm{sSC}^{+}_-}=-d_{pp}^0(-g_1-g_3+\eta_1+\eta_3),\\
&&V_{\mathrm{sSC}^{+}_+}=-d_{pp}^0(g_1+g_3+\eta_1+\eta_3)
\eea
eigenvalues in the band space read
\bea
&&g_{i}\neq 0: \mathcal{E}_{\mathrm{sSC}^{+}_-}=\frac{1}{\sqrt{2}}\left[-1,1\right], \quad \mathcal{E}_{\mathrm{sSC}^{+}_+} =\frac{1}{\sqrt{2}}\left[1,1\right]. \nonumber \\\\
&& g_{i}=0: \mathcal{E}_{\mathrm{sSC}^{+}_-}=\left[1,0\right], \quad \quad\mathcal{E}_{\mathrm{sSC}^{+}_+} =\left[0,1\right]. 
\eea

(13) The testing vertex for intra-band triplet superconductivity $H_{tSC^+}=\Delta^{t,+}_{\alpha}\left(\hat{c}_{{\bf K}\alpha\uparrow}\hat{c}_{{\bf K^{\prime}}\alpha\downarrow}+\hat{c}_{{\bf K}\alpha\downarrow}\hat{c}_{{\bf K^{\prime}}\alpha\uparrow}\right)$,
\bea
\frac{d}{d y}\left[\begin{array}{c}
\Delta^{t,+}_{+} \\
\Delta^{t,+}_{-} \\
\end{array}\right]=-d_{pp}^{Q}\left[\begin{array}{cc}
\eta_1-\eta_3 & g_1-g_3  \\
g_1-g_3  & \eta_1-\eta_3  \\
\end{array}\right] \left[\begin{array}{c}
\Delta^{t,+}_{+} \\
\Delta^{t,+}_{-} \\
\end{array}\right],
\eea
which be decoupled into two channels with eigenvalues,
\bea
&&V_{\mathrm{tSC}^{+}_-}=-d_{pp}^0(-g_1+g_3+\eta_1-\eta_3),\\
&&V_{\mathrm{tSC}^{+}_+}=-d_{pp}^0(g_1-g_3+\eta_1-\eta_3)
\eea
and the corresponding eigenvalues in the band space read,
\bea
&&g_{i}\neq 0: \mathcal{E}_{\mathrm{tSC}^+_-}=\frac{1}{\sqrt{2}}\left[-1,1\right], \quad \mathcal{E}_{\mathrm{tSC}^+_+} =\frac{1}{\sqrt{2}}\left[1,1\right].\nonumber \\ \\
&&g_{i}=0: \mathcal{E}_{\mathrm{tSC}^+_-}=\left[1,0\right], \quad \quad\mathcal{E}_{\mathrm{tSC}^+_+} =\left[0,1\right]. 
\eea

(14) The testing vertex for inter-band singlet superconductivity $H_{sSC^-}=\Delta^{s,-}_{\alpha}\left(\hat{c}_{{\bf K}\alpha\uparrow} \hat{c}_{{\bf K^{\prime}}\bar{\alpha}\downarrow} -\hat{c}_{{\bf K}\alpha\downarrow} \hat{c}_{{\bf K^{\prime}}\bar{\alpha}\uparrow} \right)$,
\bea
\frac{d}{d y}\left[\begin{array}{c}
\Delta^{s,-}_{+} \\
\Delta^{s,-}_{-} \\
\end{array}\right]=-d_{pp}^{\pm,0}\left[\begin{array}{cc}
\lambda_1+\kappa_3 & \lambda_3+\kappa_1  \\
\lambda_3+\kappa_1 & \lambda_1+\kappa_3  \\
\end{array}\right] \left[\begin{array}{c}
\Delta^{s,-}_{+} \\
\Delta^{s,-}_{-} \\
\end{array}\right],
\eea
which be decoupled into two channels with eigenvalues,
\bea
&&V_{\mathrm{sSC}^{-}_-}=-d_{pp}^{\pm,0}(\lambda_1-\lambda_3-\kappa_1+\kappa_3),\\
&&V_{\mathrm{sSC}^{-}_+}=-d_{pp}^{\pm,0}(\lambda_1+\lambda_3+\kappa_1+\kappa_3)
\eea
and the corresponding eigenvalues in the band space read,
\bea
\mathcal{E}_{\mathrm{sSC}^-_-}=\frac{1}{\sqrt{2}}\left[-1,1\right], \quad \mathcal{E}_{\mathrm{sSC}^-_+} =\frac{1}{\sqrt{2}}\left[1,1\right].
\eea

(15) The testing vertex for inter-band triplet superconductivity $H_{tSC^-}=\Delta^{t,-}_{\alpha}\left(\hat{c}_{{\bf K}\alpha\uparrow} \hat{c}_{{\bf K^{\prime}}\bar{\alpha}\downarrow} +\hat{c}_{{\bf K}\alpha\downarrow} \hat{c}_{{\bf K^{\prime}}\bar{\alpha}\uparrow} \right)$,
\bea
\frac{d}{d y}\left[\begin{array}{c}
\Delta^{t,-}_{+} \\
\Delta^{t,-}_{-} \\
\end{array}\right]=-d_{pp}^{\pm,0}\left[\begin{array}{cc}
\lambda_1-\kappa_3 & -\lambda_3+\kappa_1  \\
-\lambda_3+\kappa_1 & \lambda_1-\kappa_3  \\
\end{array}\right] \left[\begin{array}{c}
\Delta^{t,-}_{+} \\
\Delta^{t,-}_{-} \\
\end{array}\right],
\eea
which be decoupled into two channels with eigenvalues,
\bea
&&V_{\mathrm{tSC}^{-}_+}=-d_{pp}^{\pm,0}(\lambda_1-\lambda_3+\kappa_1-\kappa_3),\\
&&V_{\mathrm{tSC}^{-}_2}=-d_{pp}^{\pm,0}(\lambda_1+\lambda_3-\kappa_1-\kappa_3)
\eea
and the corresponding eigenvalues in the band space read,
\bea
\mathcal{E}_{\mathrm{tSC}^-_+}=\frac{1}{\sqrt{2}}\left[1,1\right], \quad \mathcal{E}_{\mathrm{tSC}^-_-} =\frac{1}{\sqrt{2}}\left[-1,1\right].
\eea

\subsection{Stable Fixed trajectories}\label{sec:FT}
In this section, we discuss the fixed trajectories of the RG flow. As mentioned above, in the vicinity of the critical RG time $y_c$ where coupling constants diverge, the coupling constant $\phi_i$ exhibit the scaling behavior as $\phi_i(y)=\Phi_i/(y_c-y)$. Substituting this scaling ansatz into the RG equations allows us to determine the corresponding fixed trajectories ${\Phi_i}$. Among these FTs, the physically relevant phases are associated with the stable trajectories, which remain stable against small perturbations.  Since the ratios of the coupling constants approach constants near $y_c$, we introduce the dimensionless ratios $\gamma_i=\tilde{\phi}_i/\eta_1$ where we assume that $\eta_1=P/(y_c-y)$ with the constant number $P\neq 0$. Here, $\tilde{\phi}_i$ collectively denotes $\eta_2$, $\eta_3$, $\kappa_l$, $\lambda_l$, and $g_l$, with $l=1,2,3$.  By setting $\ln|\eta_1|$ as new RG time, the RG equations for the ratios can be written as
\bea
\tilde{\beta}_i(\{\gamma_l\})=\frac{\partial \gamma_i}{\partial \ln|\eta_1|}=\frac{\partial (\tilde{\phi}_i/\eta_1)}{\partial \ln|\eta_1|}=\frac{\partial \tilde{\phi}_i/\partial y}{\partial \eta_1/\partial y}-\gamma_i.
\eea
The fixed points of these ratio-flow equations are given by $\gamma_i^*=\frac{\tilde{\Phi}_i}{P}$, where $\tilde{\Phi}_i$ denotes the corresponding component of the fixed trajectory. To analyze the stability of the corresponding FTs, we introduce the stability matrix ${\bf S}$ whose elements are defined as ${\bf S}_{ij}=\partial \tilde{\beta}_i/\partial \gamma_j|_{(\gamma_i^*)}$. A fixed trajectory is regarded as stable when all eigenvalues of the corresponding stability matrix have non-positive real parts. In the following table \ref{tab:FTs}, we list all stable FTs together with their corresponding leading instabilities.
\begin{table*}[t]
\caption{Since coupling constant $\phi_i(y)=\Phi_i/(y_c-y)$ with a constant number $\Phi_i$, we label the FTs as (\{$\Phi_i$\}).}
\label{tab:FTs}
\centering
\renewcommand{\arraystretch}{1.25}
\begin{tabular}{@{}l c l c l@{}}
\toprule
No. &  FTs & The leading instability \\
\midrule
FT$_1$ &
(-0.068,0.014,-0.099,0.,0.,0.,0.,0.,0.,-0.079,0.,-0.079) & sSC$^+_+$  \\

FT$_2$ & (-0.068,0.014,-0.099,0.,0.,0.,0.,0.,0.,0.079,0.,0.079) & sSC$^+_-$  \\

FT$_3$ & (0.001,0.003,0.,-0.058,-0.064,0.,-0.003,-0.013,0.,0.056,0.051,0) & siEXC$_2$  \\

FT$_4$ & (0.001,0.003,0.,0.058,-0.064,0.,-0.003,-0.013,0.,-0.056,0.051,0.) & siEXC$_1$  \\

FT$_5$ & (-0.174,-0.152,0.,0.,0.,0.,-0.174,-0.174,0.,0.,0.,0.) & n$_c$  \\

FT$_6$ & (0.174,-0.152,0.,0.,0.,0.,0.174,-0.174,0.,0.,0.,0.) &  n$_v$  \\

FT$_7$ & (0.001,0.003,0.,0.058,-0.064,0.,-0.003,-0.013,0.,0.056,-0.051,0.) & srEXC$_1$  \\

FT$_8$ & (0.001,0.003,0.,-0.058,-0.064,0.,-0.003,-0.013,0.,-0.056,-0.051,0.) & srEXC$_2$ \\
\bottomrule
\end{tabular}
\end{table*}

\bibliographystyle{apsrev4-2}
\bibliography{tfhovhs_references}

\begin{thebibliography}{59}%
\makeatletter
\providecommand \@ifxundefined [1]{%
 \@ifx{#1\undefined}
}%
\providecommand \@ifnum [1]{%
 \ifnum #1\expandafter \@firstoftwo
 \else \expandafter \@secondoftwo
 \fi
}%
\providecommand \@ifx [1]{%
 \ifx #1\expandafter \@firstoftwo
 \else \expandafter \@secondoftwo
 \fi
}%
\providecommand \natexlab [1]{#1}%
\providecommand \enquote  [1]{``#1''}%
\providecommand \bibnamefont  [1]{#1}%
\providecommand \bibfnamefont [1]{#1}%
\providecommand \citenamefont [1]{#1}%
\providecommand \href@noop [0]{\@secondoftwo}%
\providecommand \href [0]{\begingroup \@sanitize@url \@href}%
\providecommand \@href[1]{\@@startlink{#1}\@@href}%
\providecommand \@@href[1]{\endgroup#1\@@endlink}%
\providecommand \@sanitize@url [0]{\catcode `\\12\catcode `\$12\catcode
  `\&12\catcode `\#12\catcode `\^12\catcode `\_12\catcode `\%12\relax}%
\providecommand \@@startlink[1]{}%
\providecommand \@@endlink[0]{}%
\providecommand \url  [0]{\begingroup\@sanitize@url \@url }%
\providecommand \@url [1]{\endgroup\@href {#1}{\urlprefix }}%
\providecommand \urlprefix  [0]{URL }%
\providecommand \Eprint [0]{\href }%
\providecommand \doibase [0]{https://doi.org/}%
\providecommand \selectlanguage [0]{\@gobble}%
\providecommand \bibinfo  [0]{\@secondoftwo}%
\providecommand \bibfield  [0]{\@secondoftwo}%
\providecommand \translation [1]{[#1]}%
\providecommand \BibitemOpen [0]{}%
\providecommand \bibitemStop [0]{}%
\providecommand \bibitemNoStop [0]{.\EOS\space}%
\providecommand \EOS [0]{\spacefactor3000\relax}%
\providecommand \BibitemShut  [1]{\csname bibitem#1\endcsname}%
\let\auto@bib@innerbib\@empty
\bibitem [{\citenamefont {Van~Hove}(1953)}]{vanHove1953}%
  \BibitemOpen
  \bibfield  {author} {\bibinfo {author} {\bibfnamefont {L.}~\bibnamefont
  {Van~Hove}},\ }\bibfield  {title} {\bibinfo {title} {The occurrence of
  singularities in the elastic frequency distribution of a crystal},\ }\href
  {https://doi.org/10.1103/PhysRev.89.1189} {\bibfield  {journal} {\bibinfo
  {journal} {Phys. Rev.}\ }\textbf {\bibinfo {volume} {89}},\ \bibinfo {pages}
  {1189} (\bibinfo {year} {1953})}\BibitemShut {NoStop}%
\bibitem [{\citenamefont {Schulz}(1987)}]{schulz1987superconductivity}%
  \BibitemOpen
  \bibfield  {author} {\bibinfo {author} {\bibfnamefont {H.}~\bibnamefont
  {Schulz}},\ }\bibfield  {title} {\bibinfo {title} {Superconductivity and
  antiferromagnetism in the two-dimensional hubbard model: Scaling theory},\
  }\href {https://doi.org/10.1209/0295-5075/4/5/016} {\bibfield  {journal}
  {\bibinfo  {journal} {EPL (Europhysics Letters)}\ }\textbf {\bibinfo {volume}
  {4}},\ \bibinfo {pages} {609} (\bibinfo {year} {1987})}\BibitemShut {NoStop}%
\bibitem [{\citenamefont {Dzyaloshinski}(1987)}]{Dzyaloshinsk1987}%
  \BibitemOpen
  \bibfield  {author} {\bibinfo {author} {\bibfnamefont {I.}~\bibnamefont
  {Dzyaloshinski}},\ }\bibfield  {title} {\bibinfo {title} {Maximal increase of
  the superconducting transition temperature due to the presence of
  van$^\prime$t hoff singularities},\ }\href
  {https://doi.org/http://jetpletters.ru/ps/1226/article_18517.pdf} {\bibfield
  {journal} {\bibinfo  {journal} {JETP Lett.}\ }\textbf {\bibinfo {volume}
  {46}},\ \bibinfo {pages} {97} (\bibinfo {year} {1987})}\BibitemShut {NoStop}%
\bibitem [{\citenamefont {Furukawa}\ \emph {et~al.}(1998)\citenamefont
  {Furukawa}, \citenamefont {Rice},\ and\ \citenamefont
  {Salmhofer}}]{Furukawa}%
  \BibitemOpen
  \bibfield  {author} {\bibinfo {author} {\bibfnamefont {N.}~\bibnamefont
  {Furukawa}}, \bibinfo {author} {\bibfnamefont {T.~M.}\ \bibnamefont {Rice}},\
  and\ \bibinfo {author} {\bibfnamefont {M.}~\bibnamefont {Salmhofer}},\
  }\bibfield  {title} {\bibinfo {title} {Truncation of a two-dimensional fermi
  surface due to quasiparticle gap formation at the saddle points},\ }\href
  {https://doi.org/10.1103/PhysRevLett.81.3195} {\bibfield  {journal} {\bibinfo
   {journal} {Phys. Rev. Lett.}\ }\textbf {\bibinfo {volume} {81}},\ \bibinfo
  {pages} {3195} (\bibinfo {year} {1998})}\BibitemShut {NoStop}%
\bibitem [{\citenamefont {Markiewicz}(1997)}]{markiewicz1997survey}%
  \BibitemOpen
  \bibfield  {author} {\bibinfo {author} {\bibfnamefont {R.~S.}\ \bibnamefont
  {Markiewicz}},\ }\bibfield  {title} {\bibinfo {title} {A survey of the van
  hove scenario for high-tc superconductivity with special emphasis on
  pseudogaps and striped phases},\ }\href
  {https://doi.org/10.1016/S0022-3697(97)00025-5} {\bibfield  {journal}
  {\bibinfo  {journal} {Journal of Physics and Chemistry of Solids}\ }\textbf
  {\bibinfo {volume} {58}},\ \bibinfo {pages} {1179} (\bibinfo {year}
  {1997})}\BibitemShut {NoStop}%
\bibitem [{\citenamefont {Le~Hur}\ and\ \citenamefont
  {Rice}(2009)}]{le2009superconductivity}%
  \BibitemOpen
  \bibfield  {author} {\bibinfo {author} {\bibfnamefont {K.}~\bibnamefont
  {Le~Hur}}\ and\ \bibinfo {author} {\bibfnamefont {T.~M.}\ \bibnamefont
  {Rice}},\ }\bibfield  {title} {\bibinfo {title} {Superconductivity close to
  the mott state: From condensed-matter systems to superfluidity in optical
  lattices},\ }\href
  {https://doi.org/https://doi.org/10.1016/j.aop.2009.02.004} {\bibfield
  {journal} {\bibinfo  {journal} {Annals of Physics}\ }\textbf {\bibinfo
  {volume} {324}},\ \bibinfo {pages} {1452} (\bibinfo {year}
  {2009})}\BibitemShut {NoStop}%
\bibitem [{\citenamefont {Nandkishore}\ \emph {et~al.}(2012)\citenamefont
  {Nandkishore}, \citenamefont {Levitov},\ and\ \citenamefont
  {Chubukov}}]{nandkishore2012chiral}%
  \BibitemOpen
  \bibfield  {author} {\bibinfo {author} {\bibfnamefont {R.}~\bibnamefont
  {Nandkishore}}, \bibinfo {author} {\bibfnamefont {L.~S.}\ \bibnamefont
  {Levitov}},\ and\ \bibinfo {author} {\bibfnamefont {A.~V.}\ \bibnamefont
  {Chubukov}},\ }\bibfield  {title} {\bibinfo {title} {Chiral superconductivity
  from repulsive interactions in doped graphene},\ }\href
  {https://doi.org/https://doi.org/10.1038/nphys2208} {\bibfield  {journal}
  {\bibinfo  {journal} {Nature Physics}\ }\textbf {\bibinfo {volume} {8}},\
  \bibinfo {pages} {158} (\bibinfo {year} {2012})}\BibitemShut {NoStop}%
\bibitem [{\citenamefont {Lopes~dos Santos}\ \emph {et~al.}(2007)\citenamefont
  {Lopes~dos Santos}, \citenamefont {Peres},\ and\ \citenamefont
  {Castro~Neto}}]{Santos2007graphene}%
  \BibitemOpen
  \bibfield  {author} {\bibinfo {author} {\bibfnamefont {J.~M.~B.}\
  \bibnamefont {Lopes~dos Santos}}, \bibinfo {author} {\bibfnamefont
  {N.~M.~R.}\ \bibnamefont {Peres}},\ and\ \bibinfo {author} {\bibfnamefont
  {A.~H.}\ \bibnamefont {Castro~Neto}},\ }\bibfield  {title} {\bibinfo {title}
  {Graphene bilayer with a twist: Electronic structure},\ }\href
  {https://doi.org/10.1103/PhysRevLett.99.256802} {\bibfield  {journal}
  {\bibinfo  {journal} {Phys. Rev. Lett.}\ }\textbf {\bibinfo {volume} {99}},\
  \bibinfo {pages} {256802} (\bibinfo {year} {2007})}\BibitemShut {NoStop}%
\bibitem [{\citenamefont {Classen}\ \emph {et~al.}(2019)\citenamefont
  {Classen}, \citenamefont {Honerkamp},\ and\ \citenamefont
  {Scherer}}]{Classen2019triangular}%
  \BibitemOpen
  \bibfield  {author} {\bibinfo {author} {\bibfnamefont {L.}~\bibnamefont
  {Classen}}, \bibinfo {author} {\bibfnamefont {C.}~\bibnamefont {Honerkamp}},\
  and\ \bibinfo {author} {\bibfnamefont {M.~M.}\ \bibnamefont {Scherer}},\
  }\bibfield  {title} {\bibinfo {title} {Competing phases of interacting
  electrons on triangular lattices in moir\'e heterostructures},\ }\href
  {https://doi.org/10.1103/PhysRevB.99.195120} {\bibfield  {journal} {\bibinfo
  {journal} {Phys. Rev. B}\ }\textbf {\bibinfo {volume} {99}},\ \bibinfo
  {pages} {195120} (\bibinfo {year} {2019})}\BibitemShut {NoStop}%
\bibitem [{\citenamefont {Isobe}\ \emph {et~al.}(2018)\citenamefont {Isobe},
  \citenamefont {Yuan},\ and\ \citenamefont {Fu}}]{isobe2018unconventional}%
  \BibitemOpen
  \bibfield  {author} {\bibinfo {author} {\bibfnamefont {H.}~\bibnamefont
  {Isobe}}, \bibinfo {author} {\bibfnamefont {N.~F.~Q.}\ \bibnamefont {Yuan}},\
  and\ \bibinfo {author} {\bibfnamefont {L.}~\bibnamefont {Fu}},\ }\bibfield
  {title} {\bibinfo {title} {Unconventional superconductivity and density waves
  in twisted bilayer graphene},\ }\href
  {https://doi.org/10.1103/PhysRevX.8.041041} {\bibfield  {journal} {\bibinfo
  {journal} {Phys. Rev. X}\ }\textbf {\bibinfo {volume} {8}},\ \bibinfo {pages}
  {041041} (\bibinfo {year} {2018})}\BibitemShut {NoStop}%
\bibitem [{\citenamefont {Li}\ \emph {et~al.}(2010)\citenamefont {Li},
  \citenamefont {Luican}, \citenamefont {Lopes~dos Santos}, \citenamefont
  {Castro~Neto}, \citenamefont {Reina}, \citenamefont {Kong},\ and\
  \citenamefont {Andrei}}]{li2010observation}%
  \BibitemOpen
  \bibfield  {author} {\bibinfo {author} {\bibfnamefont {G.}~\bibnamefont
  {Li}}, \bibinfo {author} {\bibfnamefont {A.}~\bibnamefont {Luican}}, \bibinfo
  {author} {\bibfnamefont {J.}~\bibnamefont {Lopes~dos Santos}}, \bibinfo
  {author} {\bibfnamefont {A.}~\bibnamefont {Castro~Neto}}, \bibinfo {author}
  {\bibfnamefont {A.}~\bibnamefont {Reina}}, \bibinfo {author} {\bibfnamefont
  {J.}~\bibnamefont {Kong}},\ and\ \bibinfo {author} {\bibfnamefont
  {E.}~\bibnamefont {Andrei}},\ }\bibfield  {title} {\bibinfo {title}
  {Observation of van hove singularities in twisted graphene layers},\ }\href
  {https://doi.org/https://doi.org/10.1038/nphys1463} {\bibfield  {journal}
  {\bibinfo  {journal} {Nature physics}\ }\textbf {\bibinfo {volume} {6}},\
  \bibinfo {pages} {109} (\bibinfo {year} {2010})}\BibitemShut {NoStop}%
\bibitem [{\citenamefont {Lin}\ and\ \citenamefont
  {Nandkishore}(2019)}]{Lin2019chiral}%
  \BibitemOpen
  \bibfield  {author} {\bibinfo {author} {\bibfnamefont {Y.-P.}\ \bibnamefont
  {Lin}}\ and\ \bibinfo {author} {\bibfnamefont {R.~M.}\ \bibnamefont
  {Nandkishore}},\ }\bibfield  {title} {\bibinfo {title} {Chiral twist on the
  high-${T}_{c}$ phase diagram in moir\'e heterostructures},\ }\href
  {https://doi.org/10.1103/PhysRevB.100.085136} {\bibfield  {journal} {\bibinfo
   {journal} {Phys. Rev. B}\ }\textbf {\bibinfo {volume} {100}},\ \bibinfo
  {pages} {085136} (\bibinfo {year} {2019})}\BibitemShut {NoStop}%
\bibitem [{\citenamefont {Kim}\ \emph {et~al.}(2018)\citenamefont {Kim},
  \citenamefont {Kim}, \citenamefont {Kim}, \citenamefont {Kim}, \citenamefont
  {Park},\ and\ \citenamefont {Min}}]{Kim2018importance}%
  \BibitemOpen
  \bibfield  {author} {\bibinfo {author} {\bibfnamefont {K.}~\bibnamefont
  {Kim}}, \bibinfo {author} {\bibfnamefont {S.}~\bibnamefont {Kim}}, \bibinfo
  {author} {\bibfnamefont {J.~S.}\ \bibnamefont {Kim}}, \bibinfo {author}
  {\bibfnamefont {H.}~\bibnamefont {Kim}}, \bibinfo {author} {\bibfnamefont
  {J.-H.}\ \bibnamefont {Park}},\ and\ \bibinfo {author} {\bibfnamefont
  {B.~I.}\ \bibnamefont {Min}},\ }\bibfield  {title} {\bibinfo {title}
  {Importance of the van hove singularity in superconducting
  ${\mathrm{pdte}}_{2}$},\ }\href {https://doi.org/10.1103/PhysRevB.97.165102}
  {\bibfield  {journal} {\bibinfo  {journal} {Phys. Rev. B}\ }\textbf {\bibinfo
  {volume} {97}},\ \bibinfo {pages} {165102} (\bibinfo {year}
  {2018})}\BibitemShut {NoStop}%
\bibitem [{\citenamefont {Slagle}\ and\ \citenamefont
  {Fu}(2020)}]{Slagle2020charge}%
  \BibitemOpen
  \bibfield  {author} {\bibinfo {author} {\bibfnamefont {K.}~\bibnamefont
  {Slagle}}\ and\ \bibinfo {author} {\bibfnamefont {L.}~\bibnamefont {Fu}},\
  }\bibfield  {title} {\bibinfo {title} {Charge transfer excitations, pair
  density waves, and superconductivity in moir\'e materials},\ }\href
  {https://doi.org/10.1103/PhysRevB.102.235423} {\bibfield  {journal} {\bibinfo
   {journal} {Phys. Rev. B}\ }\textbf {\bibinfo {volume} {102}},\ \bibinfo
  {pages} {235423} (\bibinfo {year} {2020})}\BibitemShut {NoStop}%
\bibitem [{\citenamefont {Hsu}\ \emph {et~al.}(2021)\citenamefont {Hsu},
  \citenamefont {Wu},\ and\ \citenamefont {Das~Sarma}}]{Hsu2021spinvalley}%
  \BibitemOpen
  \bibfield  {author} {\bibinfo {author} {\bibfnamefont {Y.-T.}\ \bibnamefont
  {Hsu}}, \bibinfo {author} {\bibfnamefont {F.}~\bibnamefont {Wu}},\ and\
  \bibinfo {author} {\bibfnamefont {S.}~\bibnamefont {Das~Sarma}},\ }\bibfield
  {title} {\bibinfo {title} {Spin-valley locked instabilities in moir\'e
  transition metal dichalcogenides with conventional and higher-order van hove
  singularities},\ }\href {https://doi.org/10.1103/PhysRevB.104.195134}
  {\bibfield  {journal} {\bibinfo  {journal} {Phys. Rev. B}\ }\textbf {\bibinfo
  {volume} {104}},\ \bibinfo {pages} {195134} (\bibinfo {year}
  {2021})}\BibitemShut {NoStop}%
\bibitem [{\citenamefont {Wan}\ \emph {et~al.}(2023)\citenamefont {Wan},
  \citenamefont {Harsh}, \citenamefont {Dreher}, \citenamefont {de~Juan},\ and\
  \citenamefont {Ugeda}}]{wan2023superconducting}%
  \BibitemOpen
  \bibfield  {author} {\bibinfo {author} {\bibfnamefont {W.}~\bibnamefont
  {Wan}}, \bibinfo {author} {\bibfnamefont {R.}~\bibnamefont {Harsh}}, \bibinfo
  {author} {\bibfnamefont {P.}~\bibnamefont {Dreher}}, \bibinfo {author}
  {\bibfnamefont {F.}~\bibnamefont {de~Juan}},\ and\ \bibinfo {author}
  {\bibfnamefont {M.~M.}\ \bibnamefont {Ugeda}},\ }\bibfield  {title} {\bibinfo
  {title} {Superconducting dome by tuning through a van hove singularity in a
  two-dimensional metal},\ }\href
  {https://doi.org/https://doi.org/10.1038/s41699-023-00401-4} {\bibfield
  {journal} {\bibinfo  {journal} {npj 2D Mater Appl}\ }\textbf {\bibinfo
  {volume} {7}},\ \bibinfo {pages} {41} (\bibinfo {year} {2023})}\BibitemShut
  {NoStop}%
\bibitem [{\citenamefont {Kn{\"u}ppel}\ \emph {et~al.}(2025)\citenamefont
  {Kn{\"u}ppel}, \citenamefont {Zhu}, \citenamefont {Xia}, \citenamefont {Xia},
  \citenamefont {Han}, \citenamefont {Zeng}, \citenamefont {Watanabe},
  \citenamefont {Taniguchi}, \citenamefont {Shan},\ and\ \citenamefont
  {Mak}}]{knuppel2025correlated}%
  \BibitemOpen
  \bibfield  {author} {\bibinfo {author} {\bibfnamefont {P.}~\bibnamefont
  {Kn{\"u}ppel}}, \bibinfo {author} {\bibfnamefont {J.}~\bibnamefont {Zhu}},
  \bibinfo {author} {\bibfnamefont {Y.}~\bibnamefont {Xia}}, \bibinfo {author}
  {\bibfnamefont {Z.}~\bibnamefont {Xia}}, \bibinfo {author} {\bibfnamefont
  {Z.}~\bibnamefont {Han}}, \bibinfo {author} {\bibfnamefont {Y.}~\bibnamefont
  {Zeng}}, \bibinfo {author} {\bibfnamefont {K.}~\bibnamefont {Watanabe}},
  \bibinfo {author} {\bibfnamefont {T.}~\bibnamefont {Taniguchi}}, \bibinfo
  {author} {\bibfnamefont {J.}~\bibnamefont {Shan}},\ and\ \bibinfo {author}
  {\bibfnamefont {K.~F.}\ \bibnamefont {Mak}},\ }\bibfield  {title} {\bibinfo
  {title} {Correlated states controlled by a tunable van hove singularity in
  moir{\'e} wse2 bilayers},\ }\href
  {https://doi.org/https://doi.org/10.1038/s41467-025-57235-5} {\bibfield
  {journal} {\bibinfo  {journal} {Nat. Commun}\ }\textbf {\bibinfo {volume}
  {16}},\ \bibinfo {pages} {1959} (\bibinfo {year} {2025})}\BibitemShut
  {NoStop}%
\bibitem [{\citenamefont {Kiesel}\ \emph {et~al.}(2012)\citenamefont {Kiesel},
  \citenamefont {Platt}, \citenamefont {Hanke}, \citenamefont {Abanin},\ and\
  \citenamefont {Thomale}}]{Ronny2012}%
  \BibitemOpen
  \bibfield  {author} {\bibinfo {author} {\bibfnamefont {M.~L.}\ \bibnamefont
  {Kiesel}}, \bibinfo {author} {\bibfnamefont {C.}~\bibnamefont {Platt}},
  \bibinfo {author} {\bibfnamefont {W.}~\bibnamefont {Hanke}}, \bibinfo
  {author} {\bibfnamefont {D.~A.}\ \bibnamefont {Abanin}},\ and\ \bibinfo
  {author} {\bibfnamefont {R.}~\bibnamefont {Thomale}},\ }\bibfield  {title}
  {\bibinfo {title} {Competing many-body instabilities and unconventional
  superconductivity in graphene},\ }\href
  {https://doi.org/10.1103/PhysRevB.86.020507} {\bibfield  {journal} {\bibinfo
  {journal} {Phys. Rev. B}\ }\textbf {\bibinfo {volume} {86}},\ \bibinfo
  {pages} {020507(R)} (\bibinfo {year} {2012})}\BibitemShut {NoStop}%
\bibitem [{\citenamefont {Wang}\ \emph {et~al.}(2013)\citenamefont {Wang},
  \citenamefont {Li}, \citenamefont {Xiang},\ and\ \citenamefont
  {Wang}}]{qianghuawang2013}%
  \BibitemOpen
  \bibfield  {author} {\bibinfo {author} {\bibfnamefont {W.-S.}\ \bibnamefont
  {Wang}}, \bibinfo {author} {\bibfnamefont {Z.-Z.}\ \bibnamefont {Li}},
  \bibinfo {author} {\bibfnamefont {Y.-Y.}\ \bibnamefont {Xiang}},\ and\
  \bibinfo {author} {\bibfnamefont {Q.-H.}\ \bibnamefont {Wang}},\ }\bibfield
  {title} {\bibinfo {title} {Competing electronic orders on kagome lattices at
  van hove filling},\ }\href {https://doi.org/10.1103/PhysRevB.87.115135}
  {\bibfield  {journal} {\bibinfo  {journal} {Phys. Rev. B}\ }\textbf {\bibinfo
  {volume} {87}},\ \bibinfo {pages} {115135} (\bibinfo {year}
  {2013})}\BibitemShut {NoStop}%
\bibitem [{\citenamefont {Kiesel}\ \emph {et~al.}(2013)\citenamefont {Kiesel},
  \citenamefont {Platt},\ and\ \citenamefont
  {Thomale}}]{kiesel2013unconventional}%
  \BibitemOpen
  \bibfield  {author} {\bibinfo {author} {\bibfnamefont {M.~L.}\ \bibnamefont
  {Kiesel}}, \bibinfo {author} {\bibfnamefont {C.}~\bibnamefont {Platt}},\ and\
  \bibinfo {author} {\bibfnamefont {R.}~\bibnamefont {Thomale}},\ }\bibfield
  {title} {\bibinfo {title} {Unconventional fermi surface instabilities in the
  kagome hubbard model},\ }\href
  {https://doi.org/10.1103/PhysRevLett.110.126405} {\bibfield  {journal}
  {\bibinfo  {journal} {Phys. Rev. Lett.}\ }\textbf {\bibinfo {volume} {110}},\
  \bibinfo {pages} {126405} (\bibinfo {year} {2013})}\BibitemShut {NoStop}%
\bibitem [{\citenamefont {Wu}\ \emph {et~al.}(2021)\citenamefont {Wu},
  \citenamefont {Schwemmer}, \citenamefont {M{\"u}ller}, \citenamefont
  {Consiglio}, \citenamefont {Sangiovanni}, \citenamefont {Di~Sante},
  \citenamefont {Iqbal}, \citenamefont {Hanke}, \citenamefont {Schnyder},
  \citenamefont {Denner}, \citenamefont {Fischer}, \citenamefont {Neupert},\
  and\ \citenamefont {Thomale}}]{Wuprx2021}%
  \BibitemOpen
  \bibfield  {author} {\bibinfo {author} {\bibfnamefont {X.}~\bibnamefont
  {Wu}}, \bibinfo {author} {\bibfnamefont {T.}~\bibnamefont {Schwemmer}},
  \bibinfo {author} {\bibfnamefont {T.}~\bibnamefont {M{\"u}ller}}, \bibinfo
  {author} {\bibfnamefont {A.}~\bibnamefont {Consiglio}}, \bibinfo {author}
  {\bibfnamefont {G.}~\bibnamefont {Sangiovanni}}, \bibinfo {author}
  {\bibfnamefont {D.}~\bibnamefont {Di~Sante}}, \bibinfo {author}
  {\bibfnamefont {Y.}~\bibnamefont {Iqbal}}, \bibinfo {author} {\bibfnamefont
  {W.}~\bibnamefont {Hanke}}, \bibinfo {author} {\bibfnamefont {A.~P.}\
  \bibnamefont {Schnyder}}, \bibinfo {author} {\bibfnamefont {M.~M.}\
  \bibnamefont {Denner}}, \bibinfo {author} {\bibfnamefont {M.~H.}\
  \bibnamefont {Fischer}}, \bibinfo {author} {\bibfnamefont {T.}~\bibnamefont
  {Neupert}},\ and\ \bibinfo {author} {\bibfnamefont {R.}~\bibnamefont
  {Thomale}},\ }\bibfield  {title} {\bibinfo {title} {Nature of unconventional
  pairing in the kagome superconductors $a{\mathrm{v}}_{3}{\mathrm{sb}}_{5}$
  ($a=\mathrm{K},\mathrm{Rb},\mathrm{Cs}$)},\ }\href
  {https://doi.org/10.1103/PhysRevLett.127.177001} {\bibfield  {journal}
  {\bibinfo  {journal} {Phys. Rev. Lett.}\ }\textbf {\bibinfo {volume} {127}},\
  \bibinfo {pages} {177001} (\bibinfo {year} {2021})}\BibitemShut {NoStop}%
\bibitem [{\citenamefont {Hu}\ \emph {et~al.}(2022)\citenamefont {Hu},
  \citenamefont {Wu}, \citenamefont {Ortiz}, \citenamefont {Ju}, \citenamefont
  {Han}, \citenamefont {Ma}, \citenamefont {Plumb}, \citenamefont {Radovic},
  \citenamefont {Thomale}, \citenamefont {Wilson} \emph {et~al.}}]{hu2022rich}%
  \BibitemOpen
  \bibfield  {author} {\bibinfo {author} {\bibfnamefont {Y.}~\bibnamefont
  {Hu}}, \bibinfo {author} {\bibfnamefont {X.}~\bibnamefont {Wu}}, \bibinfo
  {author} {\bibfnamefont {B.~R.}\ \bibnamefont {Ortiz}}, \bibinfo {author}
  {\bibfnamefont {S.}~\bibnamefont {Ju}}, \bibinfo {author} {\bibfnamefont
  {X.}~\bibnamefont {Han}}, \bibinfo {author} {\bibfnamefont {J.}~\bibnamefont
  {Ma}}, \bibinfo {author} {\bibfnamefont {N.~C.}\ \bibnamefont {Plumb}},
  \bibinfo {author} {\bibfnamefont {M.}~\bibnamefont {Radovic}}, \bibinfo
  {author} {\bibfnamefont {R.}~\bibnamefont {Thomale}}, \bibinfo {author}
  {\bibfnamefont {S.~D.}\ \bibnamefont {Wilson}}, \emph {et~al.},\ }\bibfield
  {title} {\bibinfo {title} {Rich nature of van hove singularities in kagome
  superconductor csv3sb5},\ }\href
  {https://doi.org/https://doi.org/10.1038/s41467-022-29828-x} {\bibfield
  {journal} {\bibinfo  {journal} {Nat. Commun}\ }\textbf {\bibinfo {volume}
  {13}},\ \bibinfo {pages} {2220} (\bibinfo {year} {2022})}\BibitemShut
  {NoStop}%
\bibitem [{\citenamefont {Kang}\ \emph {et~al.}(2022)\citenamefont {Kang},
  \citenamefont {Fang}, \citenamefont {Kim}, \citenamefont {Ortiz},
  \citenamefont {Ryu}, \citenamefont {Kim}, \citenamefont {Yoo}, \citenamefont
  {Sangiovanni}, \citenamefont {Di~Sante}, \citenamefont {Park} \emph
  {et~al.}}]{kang2022twofold}%
  \BibitemOpen
  \bibfield  {author} {\bibinfo {author} {\bibfnamefont {M.}~\bibnamefont
  {Kang}}, \bibinfo {author} {\bibfnamefont {S.}~\bibnamefont {Fang}}, \bibinfo
  {author} {\bibfnamefont {J.-K.}\ \bibnamefont {Kim}}, \bibinfo {author}
  {\bibfnamefont {B.~R.}\ \bibnamefont {Ortiz}}, \bibinfo {author}
  {\bibfnamefont {S.~H.}\ \bibnamefont {Ryu}}, \bibinfo {author} {\bibfnamefont
  {J.}~\bibnamefont {Kim}}, \bibinfo {author} {\bibfnamefont {J.}~\bibnamefont
  {Yoo}}, \bibinfo {author} {\bibfnamefont {G.}~\bibnamefont {Sangiovanni}},
  \bibinfo {author} {\bibfnamefont {D.}~\bibnamefont {Di~Sante}}, \bibinfo
  {author} {\bibfnamefont {B.-G.}\ \bibnamefont {Park}}, \emph {et~al.},\
  }\bibfield  {title} {\bibinfo {title} {Twofold van hove singularity and
  origin of charge order in topological kagome superconductor csv3sb5},\ }\href
  {https://doi.org/https://doi.org/10.1038/s41567-021-01451-5} {\bibfield
  {journal} {\bibinfo  {journal} {Nature Physics}\ }\textbf {\bibinfo {volume}
  {18}},\ \bibinfo {pages} {301} (\bibinfo {year} {2022})}\BibitemShut
  {NoStop}%
\bibitem [{\citenamefont {Scammell}\ \emph {et~al.}(2023)\citenamefont
  {Scammell}, \citenamefont {Ingham}, \citenamefont {Li},\ and\ \citenamefont
  {Sushkov}}]{scammell2023chiral}%
  \BibitemOpen
  \bibfield  {author} {\bibinfo {author} {\bibfnamefont {H.~D.}\ \bibnamefont
  {Scammell}}, \bibinfo {author} {\bibfnamefont {J.}~\bibnamefont {Ingham}},
  \bibinfo {author} {\bibfnamefont {T.}~\bibnamefont {Li}},\ and\ \bibinfo
  {author} {\bibfnamefont {O.~P.}\ \bibnamefont {Sushkov}},\ }\bibfield
  {title} {\bibinfo {title} {Chiral excitonic order from twofold van hove
  singularities in kagome metals},\ }\href
  {https://doi.org/https://doi.org/10.1038/s41467-023-35987-2} {\bibfield
  {journal} {\bibinfo  {journal} {Nat. Commun}\ }\textbf {\bibinfo {volume}
  {14}},\ \bibinfo {pages} {605} (\bibinfo {year} {2023})}\BibitemShut
  {NoStop}%
\bibitem [{\citenamefont {Shtyk}\ \emph {et~al.}(2017)\citenamefont {Shtyk},
  \citenamefont {Goldstein},\ and\ \citenamefont {Chamon}}]{Shtyk2017electr}%
  \BibitemOpen
  \bibfield  {author} {\bibinfo {author} {\bibfnamefont {A.}~\bibnamefont
  {Shtyk}}, \bibinfo {author} {\bibfnamefont {G.}~\bibnamefont {Goldstein}},\
  and\ \bibinfo {author} {\bibfnamefont {C.}~\bibnamefont {Chamon}},\
  }\bibfield  {title} {\bibinfo {title} {Electrons at the monkey saddle: A
  multicritical lifshitz point},\ }\href
  {https://doi.org/10.1103/PhysRevB.95.035137} {\bibfield  {journal} {\bibinfo
  {journal} {Phys. Rev. B}\ }\textbf {\bibinfo {volume} {95}},\ \bibinfo
  {pages} {035137} (\bibinfo {year} {2017})}\BibitemShut {NoStop}%
\bibitem [{\citenamefont {Yuan}\ \emph {et~al.}(2019)\citenamefont {Yuan},
  \citenamefont {Isobe},\ and\ \citenamefont {Fu}}]{yuan2019magic}%
  \BibitemOpen
  \bibfield  {author} {\bibinfo {author} {\bibfnamefont {N.~F.}\ \bibnamefont
  {Yuan}}, \bibinfo {author} {\bibfnamefont {H.}~\bibnamefont {Isobe}},\ and\
  \bibinfo {author} {\bibfnamefont {L.}~\bibnamefont {Fu}},\ }\bibfield
  {title} {\bibinfo {title} {Magic of high-order van hove singularity},\ }\href
  {https://doi.org/https://doi.org/10.1038/s41467-019-13670-9} {\bibfield
  {journal} {\bibinfo  {journal} {Nature communications}\ }\textbf {\bibinfo
  {volume} {10}},\ \bibinfo {pages} {5769} (\bibinfo {year}
  {2019})}\BibitemShut {NoStop}%
\bibitem [{\citenamefont {Isobe}\ and\ \citenamefont
  {Fu}(2019)}]{Isobe2019supermetal}%
  \BibitemOpen
  \bibfield  {author} {\bibinfo {author} {\bibfnamefont {H.}~\bibnamefont
  {Isobe}}\ and\ \bibinfo {author} {\bibfnamefont {L.}~\bibnamefont {Fu}},\
  }\bibfield  {title} {\bibinfo {title} {Supermetal},\ }\href
  {https://doi.org/10.1103/PhysRevResearch.1.033206} {\bibfield  {journal}
  {\bibinfo  {journal} {Phys. Rev. Res.}\ }\textbf {\bibinfo {volume} {1}},\
  \bibinfo {pages} {033206} (\bibinfo {year} {2019})}\BibitemShut {NoStop}%
\bibitem [{\citenamefont {Classen}\ \emph {et~al.}(2020)\citenamefont
  {Classen}, \citenamefont {Chubukov}, \citenamefont {Honerkamp},\ and\
  \citenamefont {Scherer}}]{classen2020}%
  \BibitemOpen
  \bibfield  {author} {\bibinfo {author} {\bibfnamefont {L.}~\bibnamefont
  {Classen}}, \bibinfo {author} {\bibfnamefont {A.~V.}\ \bibnamefont
  {Chubukov}}, \bibinfo {author} {\bibfnamefont {C.}~\bibnamefont
  {Honerkamp}},\ and\ \bibinfo {author} {\bibfnamefont {M.~M.}\ \bibnamefont
  {Scherer}},\ }\bibfield  {title} {\bibinfo {title} {Competing orders at
  higher-order van hove points},\ }\href
  {https://doi.org/10.1103/PhysRevB.102.125141} {\bibfield  {journal} {\bibinfo
   {journal} {Phys. Rev. B}\ }\textbf {\bibinfo {volume} {102}},\ \bibinfo
  {pages} {125141} (\bibinfo {year} {2020})}\BibitemShut {NoStop}%
\bibitem [{\citenamefont {Efremov}\ \emph {et~al.}(2019)\citenamefont
  {Efremov}, \citenamefont {Shtyk}, \citenamefont {Rost}, \citenamefont
  {Chamon}, \citenamefont {Mackenzie},\ and\ \citenamefont
  {Betouras}}]{Efremov2019PRL}%
  \BibitemOpen
  \bibfield  {author} {\bibinfo {author} {\bibfnamefont {D.~V.}\ \bibnamefont
  {Efremov}}, \bibinfo {author} {\bibfnamefont {A.}~\bibnamefont {Shtyk}},
  \bibinfo {author} {\bibfnamefont {A.~W.}\ \bibnamefont {Rost}}, \bibinfo
  {author} {\bibfnamefont {C.}~\bibnamefont {Chamon}}, \bibinfo {author}
  {\bibfnamefont {A.~P.}\ \bibnamefont {Mackenzie}},\ and\ \bibinfo {author}
  {\bibfnamefont {J.~J.}\ \bibnamefont {Betouras}},\ }\bibfield  {title}
  {\bibinfo {title} {Multicritical fermi surface topological transitions},\
  }\href {https://doi.org/10.1103/PhysRevLett.123.207202} {\bibfield  {journal}
  {\bibinfo  {journal} {Phys. Rev. Lett.}\ }\textbf {\bibinfo {volume} {123}},\
  \bibinfo {pages} {207202} (\bibinfo {year} {2019})}\BibitemShut {NoStop}%
\bibitem [{\citenamefont {Han}\ \emph {et~al.}(2023)\citenamefont {Han},
  \citenamefont {Schnyder},\ and\ \citenamefont {Wu}}]{han2023enhanced}%
  \BibitemOpen
  \bibfield  {author} {\bibinfo {author} {\bibfnamefont {X.}~\bibnamefont
  {Han}}, \bibinfo {author} {\bibfnamefont {A.~P.}\ \bibnamefont {Schnyder}},\
  and\ \bibinfo {author} {\bibfnamefont {X.}~\bibnamefont {Wu}},\ }\bibfield
  {title} {\bibinfo {title} {Enhanced nematicity emerging from higher-order van
  hove singularities},\ }\href {https://doi.org/10.1103/PhysRevB.107.184504}
  {\bibfield  {journal} {\bibinfo  {journal} {Phys. Rev. B}\ }\textbf {\bibinfo
  {volume} {107}},\ \bibinfo {pages} {184504} (\bibinfo {year}
  {2023})}\BibitemShut {NoStop}%
\bibitem [{\citenamefont {Han}\ \emph {et~al.}(2024)\citenamefont {Han},
  \citenamefont {Zhan}, \citenamefont {Zhang}, \citenamefont {Hu},\ and\
  \citenamefont {Wu}}]{han2024robust}%
  \BibitemOpen
  \bibfield  {author} {\bibinfo {author} {\bibfnamefont {X.}~\bibnamefont
  {Han}}, \bibinfo {author} {\bibfnamefont {J.}~\bibnamefont {Zhan}}, \bibinfo
  {author} {\bibfnamefont {F.-C.}\ \bibnamefont {Zhang}}, \bibinfo {author}
  {\bibfnamefont {J.}~\bibnamefont {Hu}},\ and\ \bibinfo {author}
  {\bibfnamefont {X.}~\bibnamefont {Wu}},\ }\bibfield  {title} {\bibinfo
  {title} {Robust topological superconductivity in spin--orbit coupled systems
  at higher-order van hove filling},\ }\href
  {https://doi.org/https://doi.org/10.1016/j.scib.2023.12.005} {\bibfield
  {journal} {\bibinfo  {journal} {Science Bulletin}\ }\textbf {\bibinfo
  {volume} {69}},\ \bibinfo {pages} {319} (\bibinfo {year} {2024})}\BibitemShut
  {NoStop}%
\bibitem [{\citenamefont {Sanjeevappa}\ \emph {et~al.}(2026)\citenamefont
  {Sanjeevappa}, \citenamefont {Chandrasekaran},\ and\ \citenamefont
  {Betouras}}]{jdr9-4f95}%
  \BibitemOpen
  \bibfield  {author} {\bibinfo {author} {\bibfnamefont {C.}~\bibnamefont
  {Sanjeevappa}}, \bibinfo {author} {\bibfnamefont {A.}~\bibnamefont
  {Chandrasekaran}},\ and\ \bibinfo {author} {\bibfnamefont {J.~J.}\
  \bibnamefont {Betouras}},\ }\bibfield  {title} {\bibinfo {title} {Triplet
  superconductivity supported by an ${X}_{9}$ high-order van hove
  singularity},\ }\href {https://doi.org/10.1103/jdr9-4f95} {\bibfield
  {journal} {\bibinfo  {journal} {Phys. Rev. Res.}\ }\textbf {\bibinfo {volume}
  {8}},\ \bibinfo {pages} {023055} (\bibinfo {year} {2026})}\BibitemShut
  {NoStop}%
\bibitem [{\citenamefont {Schaibley}\ \emph {et~al.}(2016)\citenamefont
  {Schaibley}, \citenamefont {Yu}, \citenamefont {Clark}, \citenamefont
  {Rivera}, \citenamefont {Ross}, \citenamefont {Seyler}, \citenamefont {Yao},\
  and\ \citenamefont {Xu}}]{schaibley2016valleytronics}%
  \BibitemOpen
  \bibfield  {author} {\bibinfo {author} {\bibfnamefont {J.~R.}\ \bibnamefont
  {Schaibley}}, \bibinfo {author} {\bibfnamefont {H.}~\bibnamefont {Yu}},
  \bibinfo {author} {\bibfnamefont {G.}~\bibnamefont {Clark}}, \bibinfo
  {author} {\bibfnamefont {P.}~\bibnamefont {Rivera}}, \bibinfo {author}
  {\bibfnamefont {J.~S.}\ \bibnamefont {Ross}}, \bibinfo {author}
  {\bibfnamefont {K.~L.}\ \bibnamefont {Seyler}}, \bibinfo {author}
  {\bibfnamefont {W.}~\bibnamefont {Yao}},\ and\ \bibinfo {author}
  {\bibfnamefont {X.}~\bibnamefont {Xu}},\ }\bibfield  {title} {\bibinfo
  {title} {Valleytronics in 2d materials},\ }\href
  {https://doi.org/https://doi.org/10.1038/natrevmats.2016.55} {\bibfield
  {journal} {\bibinfo  {journal} {Nature Reviews Materials}\ }\textbf {\bibinfo
  {volume} {1}},\ \bibinfo {pages} {16055} (\bibinfo {year}
  {2016})}\BibitemShut {NoStop}%
\bibitem [{\citenamefont {Vitale}\ \emph {et~al.}(2018)\citenamefont {Vitale},
  \citenamefont {Nezich}, \citenamefont {Varghese}, \citenamefont {Kim},
  \citenamefont {Gedik}, \citenamefont {Jarillo-Herrero}, \citenamefont
  {Xiao},\ and\ \citenamefont {Rothschild}}]{vitale2018valleytronics}%
  \BibitemOpen
  \bibfield  {author} {\bibinfo {author} {\bibfnamefont {S.~A.}\ \bibnamefont
  {Vitale}}, \bibinfo {author} {\bibfnamefont {D.}~\bibnamefont {Nezich}},
  \bibinfo {author} {\bibfnamefont {J.~O.}\ \bibnamefont {Varghese}}, \bibinfo
  {author} {\bibfnamefont {P.}~\bibnamefont {Kim}}, \bibinfo {author}
  {\bibfnamefont {N.}~\bibnamefont {Gedik}}, \bibinfo {author} {\bibfnamefont
  {P.}~\bibnamefont {Jarillo-Herrero}}, \bibinfo {author} {\bibfnamefont
  {D.}~\bibnamefont {Xiao}},\ and\ \bibinfo {author} {\bibfnamefont
  {M.}~\bibnamefont {Rothschild}},\ }\bibfield  {title} {\bibinfo {title}
  {Valleytronics: opportunities, challenges, and paths forward},\ }\href
  {https://doi.org/https://doi.org/10.1002/smll.201801483} {\bibfield
  {journal} {\bibinfo  {journal} {Small}\ }\textbf {\bibinfo {volume} {14}},\
  \bibinfo {pages} {1801483} (\bibinfo {year} {2018})}\BibitemShut {NoStop}%
\bibitem [{\citenamefont {Bi}\ and\ \citenamefont
  {Fu}(2021)}]{bi2021excitonic}%
  \BibitemOpen
  \bibfield  {author} {\bibinfo {author} {\bibfnamefont {Z.}~\bibnamefont
  {Bi}}\ and\ \bibinfo {author} {\bibfnamefont {L.}~\bibnamefont {Fu}},\
  }\bibfield  {title} {\bibinfo {title} {Excitonic density wave and spin-valley
  superfluid in bilayer transition metal dichalcogenide},\ }\href
  {https://doi.org/https://doi.org/10.1038/s41467-020-20802-z} {\bibfield
  {journal} {\bibinfo  {journal} {Nature communications}\ }\textbf {\bibinfo
  {volume} {12}},\ \bibinfo {pages} {642} (\bibinfo {year} {2021})}\BibitemShut
  {NoStop}%
\bibitem [{\citenamefont {Wu}\ \emph {et~al.}(2023)\citenamefont {Wu},
  \citenamefont {Wu},\ and\ \citenamefont {Wu}}]{wu2023pair}%
  \BibitemOpen
  \bibfield  {author} {\bibinfo {author} {\bibfnamefont {Z.}~\bibnamefont
  {Wu}}, \bibinfo {author} {\bibfnamefont {Y.-M.}\ \bibnamefont {Wu}},\ and\
  \bibinfo {author} {\bibfnamefont {F.}~\bibnamefont {Wu}},\ }\bibfield
  {title} {\bibinfo {title} {Pair density wave and loop current promoted by van
  hove singularities in moir{\'e} systems},\ }\href
  {https://doi.org/https://journals.aps.org/prb/abstract/10.1103/PhysRevB.107.045122}
  {\bibfield  {journal} {\bibinfo  {journal} {Physical Review B}\ }\textbf
  {\bibinfo {volume} {107}},\ \bibinfo {pages} {045122} (\bibinfo {year}
  {2023})}\BibitemShut {NoStop}%
\bibitem [{\citenamefont {Keldysh}\ and\ \citenamefont
  {Kopaev}(2024)}]{keldysh2024possible}%
  \BibitemOpen
  \bibfield  {author} {\bibinfo {author} {\bibfnamefont {L.}~\bibnamefont
  {Keldysh}}\ and\ \bibinfo {author} {\bibfnamefont {Y.~V.}\ \bibnamefont
  {Kopaev}},\ }\bibfield  {title} {\bibinfo {title} {Possible instability of
  the semimetallic state toward coulomb interaction},\ }in\ \href
  {https://doi.org/https://www.worldscientific.com/doi/abs/10.1142/9789811279461_0006}
  {\emph {\bibinfo {booktitle} {Selected Papers of Leonid V Keldysh}}}\
  (\bibinfo  {publisher} {World Scientific},\ \bibinfo {year} {2024})\ pp.\
  \bibinfo {pages} {41--46}\BibitemShut {NoStop}%
\bibitem [{\citenamefont {J\'erome}\ \emph {et~al.}(1967)\citenamefont
  {J\'erome}, \citenamefont {Rice},\ and\ \citenamefont
  {Kohn}}]{Kohn1967exictonicIn}%
  \BibitemOpen
  \bibfield  {author} {\bibinfo {author} {\bibfnamefont {D.}~\bibnamefont
  {J\'erome}}, \bibinfo {author} {\bibfnamefont {T.~M.}\ \bibnamefont {Rice}},\
  and\ \bibinfo {author} {\bibfnamefont {W.}~\bibnamefont {Kohn}},\ }\bibfield
  {title} {\bibinfo {title} {Excitonic insulator},\ }\href
  {https://doi.org/10.1103/PhysRev.158.462} {\bibfield  {journal} {\bibinfo
  {journal} {Phys. Rev.}\ }\textbf {\bibinfo {volume} {158}},\ \bibinfo {pages}
  {462} (\bibinfo {year} {1967})}\BibitemShut {NoStop}%
\bibitem [{\citenamefont {Halperin}\ and\ \citenamefont
  {Rice}(1968)}]{halperin1968excitonic}%
  \BibitemOpen
  \bibfield  {author} {\bibinfo {author} {\bibfnamefont {B.}~\bibnamefont
  {Halperin}}\ and\ \bibinfo {author} {\bibfnamefont {T.}~\bibnamefont
  {Rice}},\ }\bibfield  {title} {\bibinfo {title} {The excitonic state at the
  semiconductor-semimetal transition},\ }in\ \href
  {https://doi.org/https://www.sciencedirect.com/science/chapter/bookseries/abs/pii/S0081194708607407}
  {\emph {\bibinfo {booktitle} {Solid State Physics}}},\ Vol.~\bibinfo {volume}
  {21}\ (\bibinfo  {publisher} {Elsevier},\ \bibinfo {year} {1968})\ pp.\
  \bibinfo {pages} {115--192}\BibitemShut {NoStop}%
\bibitem [{\citenamefont {Littlewood}\ and\ \citenamefont
  {Zhu}(1996)}]{littlewood1996possibilities}%
  \BibitemOpen
  \bibfield  {author} {\bibinfo {author} {\bibfnamefont {P.}~\bibnamefont
  {Littlewood}}\ and\ \bibinfo {author} {\bibfnamefont {X.}~\bibnamefont
  {Zhu}},\ }\bibfield  {title} {\bibinfo {title} {Possibilities for exciton
  condensation in semiconductor quantum-well structures},\ }\href
  {https://doi.org/10.1088/0031-8949/1996/T68/008} {\bibfield  {journal}
  {\bibinfo  {journal} {Physica Scripta}\ }\textbf {\bibinfo {volume} {1996}},\
  \bibinfo {pages} {56} (\bibinfo {year} {1996})}\BibitemShut {NoStop}%
\bibitem [{\citenamefont {Portengen}\ \emph {et~al.}(1996)\citenamefont
  {Portengen}, \citenamefont {\"Ostreich},\ and\ \citenamefont
  {Sham}}]{portengen1996theory}%
  \BibitemOpen
  \bibfield  {author} {\bibinfo {author} {\bibfnamefont {T.}~\bibnamefont
  {Portengen}}, \bibinfo {author} {\bibfnamefont {T.}~\bibnamefont
  {\"Ostreich}},\ and\ \bibinfo {author} {\bibfnamefont {L.~J.}\ \bibnamefont
  {Sham}},\ }\bibfield  {title} {\bibinfo {title} {Theory of electronic
  ferroelectricity},\ }\href {https://doi.org/10.1103/PhysRevB.54.17452}
  {\bibfield  {journal} {\bibinfo  {journal} {Phys. Rev. B}\ }\textbf {\bibinfo
  {volume} {54}},\ \bibinfo {pages} {17452} (\bibinfo {year}
  {1996})}\BibitemShut {NoStop}%
\bibitem [{\citenamefont {Cercellier}\ \emph {et~al.}(2007)\citenamefont
  {Cercellier}, \citenamefont {Monney}, \citenamefont {Clerc}, \citenamefont
  {Battaglia}, \citenamefont {Despont}, \citenamefont {Garnier}, \citenamefont
  {Beck}, \citenamefont {Aebi}, \citenamefont {Patthey}, \citenamefont
  {Berger},\ and\ \citenamefont {Forr\'o}}]{cercellier2007evidence}%
  \BibitemOpen
  \bibfield  {author} {\bibinfo {author} {\bibfnamefont {H.}~\bibnamefont
  {Cercellier}}, \bibinfo {author} {\bibfnamefont {C.}~\bibnamefont {Monney}},
  \bibinfo {author} {\bibfnamefont {F.}~\bibnamefont {Clerc}}, \bibinfo
  {author} {\bibfnamefont {C.}~\bibnamefont {Battaglia}}, \bibinfo {author}
  {\bibfnamefont {L.}~\bibnamefont {Despont}}, \bibinfo {author} {\bibfnamefont
  {M.~G.}\ \bibnamefont {Garnier}}, \bibinfo {author} {\bibfnamefont
  {H.}~\bibnamefont {Beck}}, \bibinfo {author} {\bibfnamefont {P.}~\bibnamefont
  {Aebi}}, \bibinfo {author} {\bibfnamefont {L.}~\bibnamefont {Patthey}},
  \bibinfo {author} {\bibfnamefont {H.}~\bibnamefont {Berger}},\ and\ \bibinfo
  {author} {\bibfnamefont {L.}~\bibnamefont {Forr\'o}},\ }\bibfield  {title}
  {\bibinfo {title} {Evidence for an excitonic insulator phase in
  $1t\mathrm{\text{\ensuremath{-}}}{\mathrm{tise}}_{2}$},\ }\href
  {https://doi.org/10.1103/PhysRevLett.99.146403} {\bibfield  {journal}
  {\bibinfo  {journal} {Phys. Rev. Lett.}\ }\textbf {\bibinfo {volume} {99}},\
  \bibinfo {pages} {146403} (\bibinfo {year} {2007})}\BibitemShut {NoStop}%
\bibitem [{\citenamefont {Zhu}\ \emph {et~al.}(2015)\citenamefont {Zhu},
  \citenamefont {Chen},\ and\ \citenamefont {Cui}}]{zhu2015exciton}%
  \BibitemOpen
  \bibfield  {author} {\bibinfo {author} {\bibfnamefont {B.}~\bibnamefont
  {Zhu}}, \bibinfo {author} {\bibfnamefont {X.}~\bibnamefont {Chen}},\ and\
  \bibinfo {author} {\bibfnamefont {X.}~\bibnamefont {Cui}},\ }\bibfield
  {title} {\bibinfo {title} {Exciton binding energy of monolayer ws2},\ }\href
  {https://doi.org/https://doi.org/10.1038/srep09218} {\bibfield  {journal}
  {\bibinfo  {journal} {Scientific reports}\ }\textbf {\bibinfo {volume} {5}},\
  \bibinfo {pages} {9218} (\bibinfo {year} {2015})}\BibitemShut {NoStop}%
\bibitem [{\citenamefont {Liu}\ \emph {et~al.}(2017)\citenamefont {Liu},
  \citenamefont {Watanabe}, \citenamefont {Taniguchi}, \citenamefont
  {Halperin},\ and\ \citenamefont {Kim}}]{liu2017quantum}%
  \BibitemOpen
  \bibfield  {author} {\bibinfo {author} {\bibfnamefont {X.}~\bibnamefont
  {Liu}}, \bibinfo {author} {\bibfnamefont {K.}~\bibnamefont {Watanabe}},
  \bibinfo {author} {\bibfnamefont {T.}~\bibnamefont {Taniguchi}}, \bibinfo
  {author} {\bibfnamefont {B.~I.}\ \bibnamefont {Halperin}},\ and\ \bibinfo
  {author} {\bibfnamefont {P.}~\bibnamefont {Kim}},\ }\bibfield  {title}
  {\bibinfo {title} {Quantum hall drag of exciton condensate in graphene},\
  }\href {https://doi.org/https://doi.org/10.1038/nphys4116} {\bibfield
  {journal} {\bibinfo  {journal} {Nat. Phys.}\ }\textbf {\bibinfo {volume}
  {13}},\ \bibinfo {pages} {746} (\bibinfo {year} {2017})}\BibitemShut
  {NoStop}%
\bibitem [{\citenamefont {Kogar}\ \emph {et~al.}(2017)\citenamefont {Kogar},
  \citenamefont {Rak}, \citenamefont {Vig}, \citenamefont {Husain},
  \citenamefont {Flicker}, \citenamefont {Joe}, \citenamefont {Venema},
  \citenamefont {MacDougall}, \citenamefont {Chiang}, \citenamefont {Fradkin}
  \emph {et~al.}}]{kogar2017signatures}%
  \BibitemOpen
  \bibfield  {author} {\bibinfo {author} {\bibfnamefont {A.}~\bibnamefont
  {Kogar}}, \bibinfo {author} {\bibfnamefont {M.~S.}\ \bibnamefont {Rak}},
  \bibinfo {author} {\bibfnamefont {S.}~\bibnamefont {Vig}}, \bibinfo {author}
  {\bibfnamefont {A.~A.}\ \bibnamefont {Husain}}, \bibinfo {author}
  {\bibfnamefont {F.}~\bibnamefont {Flicker}}, \bibinfo {author} {\bibfnamefont
  {Y.~I.}\ \bibnamefont {Joe}}, \bibinfo {author} {\bibfnamefont
  {L.}~\bibnamefont {Venema}}, \bibinfo {author} {\bibfnamefont {G.~J.}\
  \bibnamefont {MacDougall}}, \bibinfo {author} {\bibfnamefont {T.~C.}\
  \bibnamefont {Chiang}}, \bibinfo {author} {\bibfnamefont {E.}~\bibnamefont
  {Fradkin}}, \emph {et~al.},\ }\bibfield  {title} {\bibinfo {title}
  {Signatures of exciton condensation in a transition metal dichalcogenide},\
  }\href
  {https://doi.org/https://www.science.org/doi/pdf/10.1126/science.aam6432}
  {\bibfield  {journal} {\bibinfo  {journal} {Science}\ }\textbf {\bibinfo
  {volume} {358}},\ \bibinfo {pages} {1314} (\bibinfo {year}
  {2017})}\BibitemShut {NoStop}%
\bibitem [{\citenamefont {Wang}\ \emph {et~al.}(2019)\citenamefont {Wang},
  \citenamefont {Rhodes}, \citenamefont {Watanabe}, \citenamefont {Taniguchi},
  \citenamefont {Hone}, \citenamefont {Shan},\ and\ \citenamefont
  {Mak}}]{wang2019evidence}%
  \BibitemOpen
  \bibfield  {author} {\bibinfo {author} {\bibfnamefont {Z.}~\bibnamefont
  {Wang}}, \bibinfo {author} {\bibfnamefont {D.~A.}\ \bibnamefont {Rhodes}},
  \bibinfo {author} {\bibfnamefont {K.}~\bibnamefont {Watanabe}}, \bibinfo
  {author} {\bibfnamefont {T.}~\bibnamefont {Taniguchi}}, \bibinfo {author}
  {\bibfnamefont {J.~C.}\ \bibnamefont {Hone}}, \bibinfo {author}
  {\bibfnamefont {J.}~\bibnamefont {Shan}},\ and\ \bibinfo {author}
  {\bibfnamefont {K.~F.}\ \bibnamefont {Mak}},\ }\bibfield  {title} {\bibinfo
  {title} {Evidence of high-temperature exciton condensation in two-dimensional
  atomic double layers},\ }\href
  {https://doi.org/https://doi.org/10.1038/s41586-019-1591-7} {\bibfield
  {journal} {\bibinfo  {journal} {Nature}\ }\textbf {\bibinfo {volume} {574}},\
  \bibinfo {pages} {76} (\bibinfo {year} {2019})}\BibitemShut {NoStop}%
\bibitem [{\citenamefont {Ma}\ \emph {et~al.}(2021)\citenamefont {Ma},
  \citenamefont {Nguyen}, \citenamefont {Wang}, \citenamefont {Zeng},
  \citenamefont {Watanabe}, \citenamefont {Taniguchi}, \citenamefont
  {MacDonald}, \citenamefont {Mak},\ and\ \citenamefont
  {Shan}}]{ma2021strongly}%
  \BibitemOpen
  \bibfield  {author} {\bibinfo {author} {\bibfnamefont {L.}~\bibnamefont
  {Ma}}, \bibinfo {author} {\bibfnamefont {P.~X.}\ \bibnamefont {Nguyen}},
  \bibinfo {author} {\bibfnamefont {Z.}~\bibnamefont {Wang}}, \bibinfo {author}
  {\bibfnamefont {Y.}~\bibnamefont {Zeng}}, \bibinfo {author} {\bibfnamefont
  {K.}~\bibnamefont {Watanabe}}, \bibinfo {author} {\bibfnamefont
  {T.}~\bibnamefont {Taniguchi}}, \bibinfo {author} {\bibfnamefont {A.~H.}\
  \bibnamefont {MacDonald}}, \bibinfo {author} {\bibfnamefont {K.~F.}\
  \bibnamefont {Mak}},\ and\ \bibinfo {author} {\bibfnamefont {J.}~\bibnamefont
  {Shan}},\ }\bibfield  {title} {\bibinfo {title} {Strongly correlated
  excitonic insulator in atomic double layers},\ }\href
  {https://doi.org/https://doi.org/10.1038/s41586-021-03947-9} {\bibfield
  {journal} {\bibinfo  {journal} {Nature}\ }\textbf {\bibinfo {volume} {598}},\
  \bibinfo {pages} {585} (\bibinfo {year} {2021})}\BibitemShut {NoStop}%
\bibitem [{\citenamefont {Jia}\ \emph {et~al.}(2022)\citenamefont {Jia},
  \citenamefont {Wang}, \citenamefont {Chiu}, \citenamefont {Song},
  \citenamefont {Yu}, \citenamefont {J{\"a}ck}, \citenamefont {Lei},
  \citenamefont {Klemenz}, \citenamefont {Cevallos}, \citenamefont {Onyszczak}
  \emph {et~al.}}]{jia2022evidence}%
  \BibitemOpen
  \bibfield  {author} {\bibinfo {author} {\bibfnamefont {Y.}~\bibnamefont
  {Jia}}, \bibinfo {author} {\bibfnamefont {P.}~\bibnamefont {Wang}}, \bibinfo
  {author} {\bibfnamefont {C.-L.}\ \bibnamefont {Chiu}}, \bibinfo {author}
  {\bibfnamefont {Z.}~\bibnamefont {Song}}, \bibinfo {author} {\bibfnamefont
  {G.}~\bibnamefont {Yu}}, \bibinfo {author} {\bibfnamefont {B.}~\bibnamefont
  {J{\"a}ck}}, \bibinfo {author} {\bibfnamefont {S.}~\bibnamefont {Lei}},
  \bibinfo {author} {\bibfnamefont {S.}~\bibnamefont {Klemenz}}, \bibinfo
  {author} {\bibfnamefont {F.~A.}\ \bibnamefont {Cevallos}}, \bibinfo {author}
  {\bibfnamefont {M.}~\bibnamefont {Onyszczak}}, \emph {et~al.},\ }\bibfield
  {title} {\bibinfo {title} {Evidence for a monolayer excitonic insulator},\
  }\href {https://doi.org/https://doi.org/10.1038/s41567-021-01422-w}
  {\bibfield  {journal} {\bibinfo  {journal} {Nat. Phys.}\ }\textbf {\bibinfo
  {volume} {18}},\ \bibinfo {pages} {87} (\bibinfo {year} {2022})}\BibitemShut
  {NoStop}%
\bibitem [{\citenamefont {Sun}\ \emph {et~al.}(2022)\citenamefont {Sun},
  \citenamefont {Zhao}, \citenamefont {Palomaki}, \citenamefont {Fei},
  \citenamefont {Runburg}, \citenamefont {Malinowski}, \citenamefont {Huang},
  \citenamefont {Cenker}, \citenamefont {Cui}, \citenamefont {Chu} \emph
  {et~al.}}]{sun2022evidence}%
  \BibitemOpen
  \bibfield  {author} {\bibinfo {author} {\bibfnamefont {B.}~\bibnamefont
  {Sun}}, \bibinfo {author} {\bibfnamefont {W.}~\bibnamefont {Zhao}}, \bibinfo
  {author} {\bibfnamefont {T.}~\bibnamefont {Palomaki}}, \bibinfo {author}
  {\bibfnamefont {Z.}~\bibnamefont {Fei}}, \bibinfo {author} {\bibfnamefont
  {E.}~\bibnamefont {Runburg}}, \bibinfo {author} {\bibfnamefont
  {P.}~\bibnamefont {Malinowski}}, \bibinfo {author} {\bibfnamefont
  {X.}~\bibnamefont {Huang}}, \bibinfo {author} {\bibfnamefont
  {J.}~\bibnamefont {Cenker}}, \bibinfo {author} {\bibfnamefont {Y.-T.}\
  \bibnamefont {Cui}}, \bibinfo {author} {\bibfnamefont {J.-H.}\ \bibnamefont
  {Chu}}, \emph {et~al.},\ }\bibfield  {title} {\bibinfo {title} {Evidence for
  equilibrium exciton condensation in monolayer wte2},\ }\href
  {https://doi.org/https://doi.org/10.1038/s41567-021-01427-5} {\bibfield
  {journal} {\bibinfo  {journal} {Nat. Phys.}\ }\textbf {\bibinfo {volume}
  {18}},\ \bibinfo {pages} {94} (\bibinfo {year} {2022})}\BibitemShut {NoStop}%
\bibitem [{\citenamefont {Huang}\ \emph {et~al.}(2022)\citenamefont {Huang},
  \citenamefont {Choi}, \citenamefont {Shih},\ and\ \citenamefont
  {Li}}]{huang2022excitons}%
  \BibitemOpen
  \bibfield  {author} {\bibinfo {author} {\bibfnamefont {D.}~\bibnamefont
  {Huang}}, \bibinfo {author} {\bibfnamefont {J.}~\bibnamefont {Choi}},
  \bibinfo {author} {\bibfnamefont {C.-K.}\ \bibnamefont {Shih}},\ and\
  \bibinfo {author} {\bibfnamefont {X.}~\bibnamefont {Li}},\ }\bibfield
  {title} {\bibinfo {title} {Excitons in semiconductor moir{\'e}
  superlattices},\ }\href
  {https://doi.org/https://doi.org/10.1038/s41565-021-01068-y} {\bibfield
  {journal} {\bibinfo  {journal} {Nat. Nanotechnol.}\ }\textbf {\bibinfo
  {volume} {17}},\ \bibinfo {pages} {227} (\bibinfo {year} {2022})}\BibitemShut
  {NoStop}%
\bibitem [{\citenamefont {Chatterjee}\ \emph {et~al.}(2022)\citenamefont
  {Chatterjee}, \citenamefont {Wang}, \citenamefont {Berg},\ and\ \citenamefont
  {Zaletel}}]{chatterjee2022inter}%
  \BibitemOpen
  \bibfield  {author} {\bibinfo {author} {\bibfnamefont {S.}~\bibnamefont
  {Chatterjee}}, \bibinfo {author} {\bibfnamefont {T.}~\bibnamefont {Wang}},
  \bibinfo {author} {\bibfnamefont {E.}~\bibnamefont {Berg}},\ and\ \bibinfo
  {author} {\bibfnamefont {M.~P.}\ \bibnamefont {Zaletel}},\ }\bibfield
  {title} {\bibinfo {title} {Inter-valley coherent order and isospin
  fluctuation mediated superconductivity in rhombohedral trilayer graphene},\
  }\href {https://doi.org/https://doi.org/10.1038/s41467-022-33561-w}
  {\bibfield  {journal} {\bibinfo  {journal} {Nat. commun}\ }\textbf {\bibinfo
  {volume} {13}},\ \bibinfo {pages} {6013} (\bibinfo {year}
  {2022})}\BibitemShut {NoStop}%
\bibitem [{\citenamefont {You}\ and\ \citenamefont
  {Vishwanath}(2022)}]{you2022kohn}%
  \BibitemOpen
  \bibfield  {author} {\bibinfo {author} {\bibfnamefont {Y.-Z.}\ \bibnamefont
  {You}}\ and\ \bibinfo {author} {\bibfnamefont {A.}~\bibnamefont
  {Vishwanath}},\ }\bibfield  {title} {\bibinfo {title} {Kohn-luttinger
  superconductivity and intervalley coherence in rhombohedral trilayer
  graphene},\ }\href {https://doi.org/10.1103/PhysRevB.105.134524} {\bibfield
  {journal} {\bibinfo  {journal} {Phys. Rev. B}\ }\textbf {\bibinfo {volume}
  {105}},\ \bibinfo {pages} {134524} (\bibinfo {year} {2022})}\BibitemShut
  {NoStop}%
\bibitem [{\citenamefont {Liu}\ \emph {et~al.}(2024)\citenamefont {Liu},
  \citenamefont {Gupta}, \citenamefont {Choi}, \citenamefont {Vituri},
  \citenamefont {Stoyanov}, \citenamefont {Xiao}, \citenamefont {Wang},
  \citenamefont {Zhou}, \citenamefont {Barick}, \citenamefont {Taniguchi} \emph
  {et~al.}}]{liu2024visualizing}%
  \BibitemOpen
  \bibfield  {author} {\bibinfo {author} {\bibfnamefont {Y.}~\bibnamefont
  {Liu}}, \bibinfo {author} {\bibfnamefont {A.}~\bibnamefont {Gupta}}, \bibinfo
  {author} {\bibfnamefont {Y.}~\bibnamefont {Choi}}, \bibinfo {author}
  {\bibfnamefont {Y.}~\bibnamefont {Vituri}}, \bibinfo {author} {\bibfnamefont
  {H.}~\bibnamefont {Stoyanov}}, \bibinfo {author} {\bibfnamefont
  {J.}~\bibnamefont {Xiao}}, \bibinfo {author} {\bibfnamefont {Y.}~\bibnamefont
  {Wang}}, \bibinfo {author} {\bibfnamefont {H.}~\bibnamefont {Zhou}}, \bibinfo
  {author} {\bibfnamefont {B.}~\bibnamefont {Barick}}, \bibinfo {author}
  {\bibfnamefont {T.}~\bibnamefont {Taniguchi}}, \emph {et~al.},\ }\bibfield
  {title} {\bibinfo {title} {Visualizing incommensurate inter-valley coherent
  states in rhombohedral trilayer graphene},\ }\bibfield  {journal} {\bibinfo
  {journal} {arXiv preprint arXiv:2411.11163}\ }\href
  {https://doi.org/https://arxiv.org/abs/2411.11163}
  {https://arxiv.org/abs/2411.11163} (\bibinfo {year} {2024})\BibitemShut
  {NoStop}%
\bibitem [{\citenamefont {Das}\ and\ \citenamefont
  {Huang}(2025)}]{das2025momentum}%
  \BibitemOpen
  \bibfield  {author} {\bibinfo {author} {\bibfnamefont {M.}~\bibnamefont
  {Das}}\ and\ \bibinfo {author} {\bibfnamefont {C.}~\bibnamefont {Huang}},\
  }\bibfield  {title} {\bibinfo {title} {Momentum space ac josephson effect and
  intervalley coherence in multilayer graphene},\ }\bibfield  {journal}
  {\bibinfo  {journal} {Nature Communications}\ }\href
  {https://doi.org/https://doi.org/10.1038/s41467-025-67838-7}
  {https://doi.org/10.1038/s41467-025-67838-7} (\bibinfo {year}
  {2025})\BibitemShut {NoStop}%
\bibitem [{\citenamefont {Fan}\ \emph {et~al.}(2025)\citenamefont {Fan},
  \citenamefont {Guo}, \citenamefont {Li}, \citenamefont {Qiu}, \citenamefont
  {Zhou}, \citenamefont {Zhang}, \citenamefont {Liu}, \citenamefont {Wu},\ and\
  \citenamefont {Fu}}]{Fan2025visuli}%
  \BibitemOpen
  \bibfield  {author} {\bibinfo {author} {\bibfnamefont {K.}~\bibnamefont
  {Fan}}, \bibinfo {author} {\bibfnamefont {T.-F.}\ \bibnamefont {Guo}},
  \bibinfo {author} {\bibfnamefont {B.}~\bibnamefont {Li}}, \bibinfo {author}
  {\bibfnamefont {W.-X.}\ \bibnamefont {Qiu}}, \bibinfo {author} {\bibfnamefont
  {J.-W.}\ \bibnamefont {Zhou}}, \bibinfo {author} {\bibfnamefont {W.-H.}\
  \bibnamefont {Zhang}}, \bibinfo {author} {\bibfnamefont {C.-F.}\ \bibnamefont
  {Liu}}, \bibinfo {author} {\bibfnamefont {F.}~\bibnamefont {Wu}},\ and\
  \bibinfo {author} {\bibfnamefont {Y.-S.}\ \bibnamefont {Fu}},\ }\bibfield
  {title} {\bibinfo {title} {Visualization of intervalley coherent phase in
  ${\mathrm{ptse}}_{2}/\text{bilayer}$ graphene heterojunction},\ }\href
  {https://doi.org/10.1103/mbjb-x6mn} {\bibfield  {journal} {\bibinfo
  {journal} {Phys. Rev. Lett.}\ }\textbf {\bibinfo {volume} {135}},\ \bibinfo
  {pages} {066201} (\bibinfo {year} {2025})}\BibitemShut {NoStop}%
\bibitem [{\citenamefont {Bultinck}\ \emph {et~al.}(2020)\citenamefont
  {Bultinck}, \citenamefont {Khalaf}, \citenamefont {Liu}, \citenamefont
  {Chatterjee}, \citenamefont {Vishwanath},\ and\ \citenamefont
  {Zaletel}}]{Bultinck2020ground}%
  \BibitemOpen
  \bibfield  {author} {\bibinfo {author} {\bibfnamefont {N.}~\bibnamefont
  {Bultinck}}, \bibinfo {author} {\bibfnamefont {E.}~\bibnamefont {Khalaf}},
  \bibinfo {author} {\bibfnamefont {S.}~\bibnamefont {Liu}}, \bibinfo {author}
  {\bibfnamefont {S.}~\bibnamefont {Chatterjee}}, \bibinfo {author}
  {\bibfnamefont {A.}~\bibnamefont {Vishwanath}},\ and\ \bibinfo {author}
  {\bibfnamefont {M.~P.}\ \bibnamefont {Zaletel}},\ }\bibfield  {title}
  {\bibinfo {title} {Ground state and hidden symmetry of magic-angle graphene
  at even integer filling},\ }\href
  {https://doi.org/10.1103/PhysRevX.10.031034} {\bibfield  {journal} {\bibinfo
  {journal} {Phys. Rev. X}\ }\textbf {\bibinfo {volume} {10}},\ \bibinfo
  {pages} {031034} (\bibinfo {year} {2020})}\BibitemShut {NoStop}%
\bibitem [{\citenamefont {Kim}\ \emph {et~al.}(2023)\citenamefont {Kim},
  \citenamefont {Choi}, \citenamefont {Lantagne-Hurtubise}, \citenamefont
  {Lewandowski}, \citenamefont {Thomson}, \citenamefont {Kong}, \citenamefont
  {Zhou}, \citenamefont {Baum}, \citenamefont {Zhang}, \citenamefont {Holleis}
  \emph {et~al.}}]{kim2023imaging}%
  \BibitemOpen
  \bibfield  {author} {\bibinfo {author} {\bibfnamefont {H.}~\bibnamefont
  {Kim}}, \bibinfo {author} {\bibfnamefont {Y.}~\bibnamefont {Choi}}, \bibinfo
  {author} {\bibfnamefont {{\'E}.}~\bibnamefont {Lantagne-Hurtubise}}, \bibinfo
  {author} {\bibfnamefont {C.}~\bibnamefont {Lewandowski}}, \bibinfo {author}
  {\bibfnamefont {A.}~\bibnamefont {Thomson}}, \bibinfo {author} {\bibfnamefont
  {L.}~\bibnamefont {Kong}}, \bibinfo {author} {\bibfnamefont {H.}~\bibnamefont
  {Zhou}}, \bibinfo {author} {\bibfnamefont {E.}~\bibnamefont {Baum}}, \bibinfo
  {author} {\bibfnamefont {Y.}~\bibnamefont {Zhang}}, \bibinfo {author}
  {\bibfnamefont {L.}~\bibnamefont {Holleis}}, \emph {et~al.},\ }\bibfield
  {title} {\bibinfo {title} {Imaging inter-valley coherent order in magic-angle
  twisted trilayer graphene},\ }\href
  {https://doi.org/https://doi.org/10.1038/s41586-023-06663-8} {\bibfield
  {journal} {\bibinfo  {journal} {Nature}\ }\textbf {\bibinfo {volume} {623}},\
  \bibinfo {pages} {942} (\bibinfo {year} {2023})}\BibitemShut {NoStop}%
\bibitem [{\citenamefont {Zang}\ \emph {et~al.}(2021)\citenamefont {Zang},
  \citenamefont {Wang}, \citenamefont {Cano},\ and\ \citenamefont
  {Millis}}]{zang2021hartree}%
  \BibitemOpen
  \bibfield  {author} {\bibinfo {author} {\bibfnamefont {J.}~\bibnamefont
  {Zang}}, \bibinfo {author} {\bibfnamefont {J.}~\bibnamefont {Wang}}, \bibinfo
  {author} {\bibfnamefont {J.}~\bibnamefont {Cano}},\ and\ \bibinfo {author}
  {\bibfnamefont {A.~J.}\ \bibnamefont {Millis}},\ }\bibfield  {title}
  {\bibinfo {title} {Hartree-fock study of the moir{\'e} hubbard model for
  twisted bilayer transition metal dichalcogenides},\ }\href
  {https://doi.org/https://journals.aps.org/prb/abstract/10.1103/PhysRevB.104.075150}
  {\bibfield  {journal} {\bibinfo  {journal} {Physical Review B}\ }\textbf
  {\bibinfo {volume} {104}},\ \bibinfo {pages} {075150} (\bibinfo {year}
  {2021})}\BibitemShut {NoStop}%
\bibitem [{\citenamefont {Zhang}\ and\ \citenamefont
  {Senthil}(2019)}]{zhang2019bridging}%
  \BibitemOpen
  \bibfield  {author} {\bibinfo {author} {\bibfnamefont {Y.-H.}\ \bibnamefont
  {Zhang}}\ and\ \bibinfo {author} {\bibfnamefont {T.}~\bibnamefont
  {Senthil}},\ }\bibfield  {title} {\bibinfo {title} {Bridging hubbard model
  physics and quantum hall physics in trilayer graphene/h-bn moir{\'e}
  superlattice},\ }\href
  {https://doi.org/https://link.aps.org/doi/10.1103/PhysRevB.99.205150}
  {\bibfield  {journal} {\bibinfo  {journal} {Physical Review B}\ }\textbf
  {\bibinfo {volume} {99}},\ \bibinfo {pages} {205150} (\bibinfo {year}
  {2019})}\BibitemShut {NoStop}%
\end{thebibliography}%


\end{document}